\documentclass{article}
\usepackage[utf8]{inputenc}
\usepackage{setspace}
\usepackage[margin=1.25in]{geometry}
\usepackage{graphicx}
\usepackage{float}
\graphicspath{ {./figures/} }
\usepackage{subcaption}
\usepackage{amsmath}
\usepackage{lineno}
\usepackage{xcolor}
\usepackage[numbers,sort&compress]{natbib}
\usepackage{amssymb}
\usepackage{bm}
\usepackage{url}
\usepackage[breakable]{tcolorbox}
\usepackage{booktabs}
\usepackage[section]{placeins} 
\usepackage[hidelinks,bookmarksopen=true,bookmarksnumbered=true,
  pdfpagemode=UseOutlines]{hyperref}
\usepackage{bookmark}

\definecolor{draftbg}{RGB}{244,245,235}
\definecolor{draftframe}{RGB}{204,211,196}
\definecolor{drafttext}{RGB}{48,58,52}

\title{Learning the quantum information geometry of QAOA}

\author{Cong Luo \\
{\small Centre for Quantum Technologies}\\
{\small National University of Singapore, Singapore}\\
{\small \texttt{cong.luo@nus.edu.sg}}
}

\date{}

\begin{document}

\maketitle

\begin{abstract}
The quantum Fisher information matrix (QFIM) describes the local distinguishability of parameterized quantum states and supplies the geometry underlying quantum natural gradient for optimization. Acquiring this matrix during optimization, however, introduces additional quantum circuit evaluation overhead. We investigate whether the normalized QFIM of the Quantum Approximate Optimization Algorithm (QAOA) can be learned on small systems and predicted at larger system sizes and an unseen intermediate circuit depth. Our model combines a graph representation of the problem Hamiltonian with QAOA parameter embeddings through cross-attention, and constructs a symmetric positive semidefinite matrix. Shared network weights accommodate different numbers of qubits and circuit parameters. Trained on data from statevector simulations of 6, 8, and 10 qubits and QAOA depths 10 and 20, the model transfers without retraining to systems of up to 18 qubits at those depths. It also predicts geometry at the unseen intermediate depth 15, including at unseen system sizes. On larger systems at the training depths, matrix cosine similarity ranges from 0.91 to 0.96 when averaged over Trotterized quantum annealing initializations and early optimization checkpoints. We assess matrix reconstruction and preconditioned gradient alignment separately from downstream optimization tasks. Experiments on spin-glass and Max-Cut Hamiltonians demonstrate useful learned preconditioning under logical quantum query budgets, while showing that geometric accuracy alone does not necessarily translate into greater one-step energy decrease at a fixed Euclidean step length. These results suggest that QAOA geometry learned on small systems can guide optimization on larger systems without additional evaluation for estimating the QFIM during optimization.
\end{abstract}

\hypertarget{draft-main}{}

\section{Introduction}

The Quantum Approximate Optimization Algorithm (QAOA) encodes a combinatorial optimization problem in a Hamiltonian and searches for low-energy states by varying circuit parameters \citep{arxiv_1411_4028}. The sensitivity of the quantum state to the parameter variation depends on both the Hamiltonian and the current parameter values. The quantum Fisher information matrix (QFIM) describes this local sensitivity and the correlations between parameter directions \citep{braunstein_caves_1994}. Quantum natural gradient (QNG) uses this information to precondition the Euclidean energy gradient, accounting for the geometry of the parameterized states \citep{arxiv_1909_02108}.

Acquiring quantum geometry during optimization requires additional evaluations. The cost depends on the estimation procedure and target precision \citep{arxiv_2005_05172}. Block-diagonal and diagonal approximations reduce the information required but discard some cross-parameter couplings. This motivates an alternative question: can a deep learning model learn the QFIM from small simulated systems and predict it for larger systems and different circuit depth. Such a predictor must incorporate changes in graph topology, Hamiltonian coefficients, and QAOA circuit parameters.  Changing the circuit depth also changes the dimension of the matrix to be predicted.

Related learning approaches predict QAOA parameters from problem instances \citep{arxiv_2610_23296}, learn policies for parameter updates with graph-conditioned Transformers \citep{arxiv_2609_19392}, or incorporate an evaluated Fubini--Study metric into a learned optimizer \citep{arxiv_2407_14761}. A complementary approach estimates a locality-aware metric surrogate from classical shadows \citep{naved_2026_locality}. Here, we directly supervise a predictor of the normalized QFIM at a given Hamiltonian and parameter vector. Once trained, the model supplies geometric information without online metric acquisition.

We develop a graph- and parameter-conditioned neural model for this task. A graph neural network encodes Hamiltonian connectivity, coupling strengths and local fields, while parameter embeddings encode the QAOA parameters. Cross-attention combines these representations, and a Transformer models interactions between parameter tokens. A matrix output head constructs a normalized positive semidefinite (PSD) matrix prediction. We train the model using exact QFIMs and energy gradients computed offline through statevector simulation. The training objective measures both matrix reconstruction accuracy and alignment between vectors preconditioned using the predicted and reference matrices.

Our empirical study evaluates geometry prediction and downstream optimization separately. Our model trained jointly at $n=6,8,10$ qubits and QAOA depths $p=10,20$ transfers without retraining to $n=12,14,16,18$ at those depths. At structured initialization and early optimization points, mean matrix cosine similarities range from $0.91$ to $0.96$. Comparisons with structured matrix approximations, a random PSD matrix, and architecture ablations assess which information supports these predictions. We also evaluate the model's performance at the unseen intermediate depth $p=15$, including simultaneous transfer to larger system sizes $n=12,14$.

We evaluate the predicted matrices as QNG preconditioners under fixed and tuned hyperparameters, referring to this approach as Neural QNG. Although accurate geometry prediction does not guarantee the largest one-step energy decrease at a fixed Euclidean step length, avoiding online QFIM acquisition allows Neural QNG to perform more updates than exact QNG under the same logical quantum evaluation budget.  After hyperparameter tuning, Neural QNG ranks second among 12 optimizers in mean normalized area under the best-so-far solution-quality curve (AUC) across 8 problem settings. In finite-shot simulations, Neural QNG achieves higher mean AUC than Adam in 6 of 8 settings. Our main contribution is an empirical demonstration of transferable normalized-QFIM prediction and its practical utility for geometry-aware QAOA optimization.

\section{Background and problem setup}

\subsection{Ising Hamiltonian and QAOA ans\"atze}

The Ising model describes a system of binary spins with pairwise interactions and local fields \citep{lucas_2014_ising}. A particular instance can be represented by an undirected graph \(G = (V,\mathcal{E})\), with \(V\) and \(\mathcal{E}\) denoting the vertex and edge sets, respectively, together with coupling strengths \(J_{ij}\) and local fields \(h_i\).  A classical spin configuration \(\sigma=(\sigma_1,\ldots,\sigma_n)\) with \(\sigma_i \in \{-1,+1\}\) has the energy: \(E_\mathrm{cl}(\sigma) = \sum_{(i,j)\in \mathcal{E}} J_{ij} \sigma_i\sigma_j + \sum_{i\in V}h_i\sigma_i\).  Many binary combinatorial optimization problems can be expressed as minimizing an Ising energy, with spin configurations encoding candidate solutions. For example, unweighted Max-Cut instances correspond to \(J_{ij}=1\) and \(h_i=0\). Minimizing the corresponding Ising energy maximizes the number of edges connecting vertices with opposite spins. In the quantum formulation, each spin variable is represented by a Pauli-\(Z\) operator acting on the corresponding qubit, yielding the cost Hamiltonian
\begin{equation}
H_C=\sum_{(i,j)\in\mathcal{E}}J_{ij}Z_iZ_j+\sum_{i\in V}h_iZ_i.
\end{equation}

QAOA is a variational quantum algorithm using a parameterized quantum circuit and a classical optimizer to prepare low-energy states of \(H_C\) \citep{arxiv_1411_4028}. A QAOA ansatz of depth \(p\) prepares a trial state \(|\psi(\theta)\rangle\) using \(p\) layers parameterized by \(2p\) real angles \(\theta=(\gamma_1,\beta_1,\ldots,\gamma_p,\beta_p)\). Each layer consists of a problem unitary \(U_C(\gamma)=e^{-i\gamma H_C}\) followed by a mixer unitary \(U_B(\beta)=e^{-i\beta H_B}\), where \(H_B=\sum_i X_i\) and \(X_i\) denotes the Pauli-\(X\) operator acting on the \(i\)-th qubit. The parameterized state is given by:
\begin{equation}
|\psi(\theta)\rangle =
\underbrace{e^{-i\beta_p H_B}e^{-i\gamma_p H_C}}_{\text{layer }p}
\cdots
\underbrace{e^{-i\beta_1 H_B}e^{-i\gamma_1 H_C}}_{\text{layer }1}
|+\rangle^{\otimes n},
\end{equation}

where \(n = |V|\) is the number of qubits and \(|+\rangle ^{\otimes n}\) is the uniform superposition of all computational basis states. The objective is to minimize the expected energy $E(\theta) = \langle \psi(\theta)|H_C|\psi(\theta)\rangle$ by adjusting the parameters with a classical optimizer. Measuring the resulting quantum state in the computational basis yields bitstrings representing candidate solutions.

\subsection{Quantum Fisher information matrix and quantum natural gradient}

The set of parameterized quantum states \(\{|\psi(\theta)\rangle\}\) inherits a local metric from quantum state space. Equal Euclidean variations in parameter space can produce substantially different changes in the physical state. Standard gradient descent uses the Euclidean geometry of the parameter space and does not explicitly account for this geometry dependent sensitivity. For pure states, this local geometry is described by the Fubini--Study metric, or equivalently by 4 times this metric, the quantum Fisher information matrix (QFIM):

\begin{equation}
\label{eq:qfim}
F_{ij}(\theta)
=
4\operatorname{Re}\left[
\langle\partial_i\psi|\partial_j\psi\rangle
-
\langle\partial_i\psi|\psi\rangle
\langle\psi|\partial_j\psi\rangle
\right],
\end{equation}
where
\(|\partial_i\psi\rangle=\frac{\partial|\psi(\theta)\rangle}{\partial\theta_i}\)
\citep{braunstein_caves_1994,arxiv_1909_02108}. For a sufficiently small parameter displacement \(\delta\theta\), the infidelity between the corresponding quantum states is approximately
\(1-
\left|
\langle\psi(\theta)|
\psi(\theta+\delta\theta)\rangle
\right|^2
\approx
\frac14\delta\theta^{\top}
F(\theta)\delta\theta.
\) Thus, the QFIM quantifies the local sensitivity of the quantum state to changes in the circuit parameters.

QNG incorporates this geometry by preconditioning the Euclidean energy gradient. Using the QFIM convention, the regularized QNG update is
\begin{equation}
\theta_{t+1}=\theta_t-\eta\left[F(\theta_t)+\alpha I\right]^{-1}\nabla_{\theta}E(\theta_t),
\end{equation}
where \(\eta>0\) is the learning rate and \(\alpha>0\) is a regularization parameter ensuring invertibility even when the QFIM is singular.

\subsection{Quantum evaluation cost for geometry estimation}

Estimating quantum geometry during optimization introduces an additional evaluation cost beyond obtaining the energy \(E\) and its gradient \(\nabla_{\theta} E\). For $m=2p$ parameters, the QFIM contains $m(m+1)/2$ unique entries, so entrywise estimation involves a quadratic number of matrix elements. The actual circuit and shot requirements depend on the estimation protocol, measurement grouping, and desired precision. Structured approximations such as block-diagonal and diagonal QFIMs can reduce this overhead \citep{arxiv_1909_02108,arxiv_2005_05172}.

In this research, we study whether a unified deep learning model can predict the normalized QFIM from the Ising Hamiltonian and QAOA parameters across system sizes and circuit depths, thereby supplying this geometric information without acquiring the metric online. We evaluate geometry prediction accuracy and the usefulness of the learned geometry for downstream optimization tasks.

\section{Method: learning the geometry}

\subsection{Supervision data generation}
\label{sec:supervision}
We generate offline supervision data by sampling different Ising Hamiltonians and QAOA parameter vectors. Parameter samples combine scrambled Sobol sequence \citep{joe_kuo_2008}, Trotterized quantum annealing (TQA) initialization points \citep{arxiv_2101_05742}, and checkpoints along optimization trajectories from Adam \citep{kingma_ba_2015_adam} and QNG.

For each sampled Hamiltonian–parameter pair, we compute the exact pure-state QFIM and energy gradient using statevector simulation. The normalized QFIM supplies the matrix target, while the energy gradient provides supervision for preconditioned gradient accuracy.

To efficiently compute the QFIM, we cache the state immediately before each cost and mixer operation during forward circuit simulation. Let \(U_k=e^{-i\theta_k\hat{O}_k}\) denote the \(k\)-th circuit operation, where \(k=1,\ldots,m\), and \(\hat{O}_k=H_C\) for cost parameters and \(H_B\) for mixer parameters. The state immediately before applying \(U_k\) is \(|\psi_{k-1}\rangle=U_{k-1}\cdots U_1|+\rangle^{\otimes n}\).  Using this cached state, we compute the corresponding state derivative by propagating the tangent vector through the remaining circuit operations:
\begin{equation}
|\partial_k\psi\rangle=U_m\cdots U_{k+1}(-i\hat{O}_k)U_k|\psi_{k-1}\rangle.
\end{equation}
Caching avoids recomputing the preceding circuit operations for each derivative. Once all tangent vectors are available, their pairwise inner products and overlaps with the final state yield the QFIM through Equation~\ref{eq:qfim}.

\subsection{A graph- and parameter-conditioned Transformer}

\begin{figure}[!htbp]
\centering
\includegraphics[width=\linewidth]{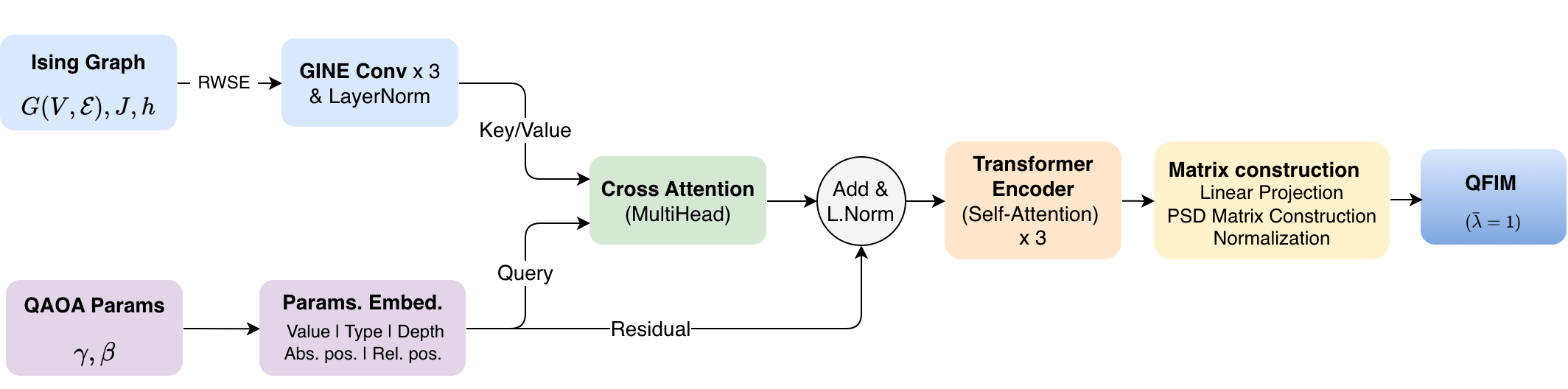}
\caption{Architecture of the normalized QFIM predictor.
The parameter embedding components are added to form one token per QAOA parameter. These tokens serve as queries, while graph-node embeddings provide keys and values for cross-attention. Following residual fusion and Transformer encoding, the matrix reconstruction head produces a PSD matrix $\widehat S\in\mathbb{R}^{2p\times2p}$, normalized to mean eigenvalue of 1.}
\label{fig:architecture}
\end{figure}

We design our architecture respecting 3 structural properties of the quantum information geometry of QAOA:  the invariance of the QFIM under qubit relabeling, the distinct roles of cost and mixer parameters, and the positive semi-definiteness of the QFIM. The architecture consists of a Hamiltonian graph encoder, a QAOA parameter embedding module, cross-attention fusion, a Transformer encoder, and a PSD matrix factorization head. Fig.~\ref{fig:architecture} illustrates the architecture.

\noindent\textbf{Hamiltonian graph encoding.}
We represent the Ising Hamiltonian as an attributed graph \(G=(V,\mathcal{E})\). Each node corresponds to a qubit and carries its local field $h_i$, while each edge carries the coupling $J_{ij}$. This representation separates the topology from the coefficients that define a Hamiltonian instance.

We augment the local fields with log-scaled degrees and random-walk structural encodings (RWSE) \citep{dwivedi_2022_rwse}.  Let $A$ be the binary adjacency matrix of the Hamiltonian, where $A_{ij}=1$ if spins $i$ and $j$ are coupled. The degree $d_i=\sum_j A_{ij}$ counts the spins directly coupled to spin $i$. We define the random-walk transition matrix
\begin{equation}
P_{ij}=
\begin{cases}
A_{ij}/d_i, & d_i>0,\\
0, & d_i=0.
\end{cases}
\end{equation}

For a non-isolated vertex \(i\), \(P_{ij}\) is the probability of moving to vertex \(j\) by uniformly selecting one of its neighbors. The diagonal entry $(P^{k_{\mathrm{RW}}})_{ii}$ gives the probability that a random walk starting at vertex $i$ returns to itself after $k_{\mathrm{RW}}$ steps:
\begin{equation}
(P^{k_{\mathrm{RW}}})_{ii}
=
\sum_{v_1,\ldots,v_{k_{\mathrm{RW}}-1}}
P_{iv_1}P_{v_1v_2}\cdots P_{v_{k_{\mathrm{RW}}-1}i}.
\end{equation}

We collect these return probabilities into the RWSE vector 
\begin{equation}
w_i
=
\left[
P_{ii},(P^2)_{ii},\ldots,
(P^{k_{\mathrm{RW}}})_{ii}
\right]
\in\mathbb{R}^{k_{\mathrm{RW}}}.
\end{equation}

The RWSE captures structural information beyond immediate neighbors, helping distinguish vertices with the same degree and local field but different surrounding connectivity.

The node feature vector is \(x_i=[h_i,\log(1+d_i), w_i]\). Separate learned linear projections map the node features and edge couplings into a shared latent space of dimension \(d_{\mathrm{model}}\), yielding \(u_i^{(0)}=E_{\mathrm{node}}(x_i)\) and \(e_{ij}=E_{\mathrm{edge}}(J_{ij})\).

We employ a Graph Isomorphism Network with Edge features
(GINE) \citep{hu_2020_gine} to aggregate information from neighboring nodes and their couplings. The \((\ell+1)\)-th GINE layer updates the node embeddings according to
\begin{equation}
u_i^{(\ell+1)}
=
\operatorname{ReLU}\!\left(
\operatorname{MLP}_{\ell+1}\!\left[
u_i^{(\ell)}
+
\sum_{j\in\Gamma(i)}
\operatorname{ReLU}\!\left(u_j^{(\ell)}+e_{ij}\right)
\right]\right),
\end{equation}

where \(\Gamma(i)\) denotes the set of neighbors of vertex \(i\). Each multilayer perceptron (MLP) contains two linear layers separated by a \(\tanh\) activation. The final node embeddings are layer-normalized and stacked as rows to form \(X_G\in\mathbb{R}^{n\times d_{\mathrm{model}}}\).

The graph encoder is permutation equivariant: relabeling qubits reorders the node embeddings without changing their associated information.

\noindent\textbf{QAOA parameter embedding.}
Each QAOA parameter is represented by a token combining its value, type, absolute and relative layer positions, and circuit depth. We first encode each parameter as a 3-component feature vector, with different encodings for cost and mixer parameters.

\begin{equation}
\phi_{\ell,\gamma}
=
[\gamma_\ell/\gamma_{\mathrm{RMS}}(p),0,0],
\qquad
\phi_{\ell,\beta}
=
[0,\cos(2\beta_\ell),\sin(2\beta_\ell)],
\end{equation}

where \(\gamma_{\mathrm{RMS}}(p)\) is the root mean square value of all cost angles from training samples at depth \(p\). Cost angles are scaled without wrapping, as Hamiltonian coefficients do not generally impose a common period. The mixer angle features encode the $\pi$-periodicity of the mixer unitary up to a global phase. A shared learned linear map \(E_{\mathrm{value}}\) projects these features into the \(d_{\mathrm{model}}\)-dimensional latent space.

We augment the value embedding with 4 additional components. The type embedding \(E_{\mathrm{type}}\) maps the cost and mixer parameter labels, represented by \(0\) and \(1\), respectively, to two learned vectors of dimension \(d_{\mathrm{model}}\).

We add a fixed sinusoidal encoding of the layer index \citep{vaswani_2017_attention}. For embedding dimension $d_{\mathrm{model}}$,
its components are
\begin{equation}
(E_{\ell}^{\mathrm{pos}})_{2j}
=\sin\!\left(\frac{\ell-1}{10000^{2j/d_{\mathrm{model}}}}\right), \quad
(E_{\ell}^{\mathrm{pos}})_{2j+1}
=\cos\!\left(\frac{\ell-1}{10000^{2j/d_{\mathrm{model}}}}\right),
\end{equation}

for $j=0,\ldots,d_{\mathrm{model}}/2-1$. The parameters within the same layer receive the same positional encoding.

Two additional learned linear projections, \(E_{\text{depth}}\) and \(E_{\text{rel}}\), encode the normalized circuit depth $p/p_{\max}$ and relative layer position $(\ell-1)/\max(p-1,1)$, respectively, where $p_{\max}$ is the configured maximum supported depth of the model. Together, these encodings allow the model to distinguish parameters at the same absolute layer position but at different relative positions within circuits of varying depths.

For a given parameter of type \(\tau\in\{\gamma,\beta\}\) in layer \(\ell\), the resulting token is
\begin{equation}
E_{\ell,\tau}
=
E_{\mathrm{value}}(\phi_{\ell,\tau})
+
E_{\mathrm{type}}(\tau)
+
E^{\mathrm{pos}}_{\ell}
+
E_{\mathrm{depth}}(p/p_{\max})
+
E_{\mathrm{rel}}\!\left(
\frac{\ell-1}{\max(p-1,1)}
\right).
\end{equation}

All components have the same latent dimension \(d_{\mathrm{model}}\) and are combined by addition. Stacking the tokens in alternating \(\gamma\)--\(\beta\) order produces a parameter representation \(H_{\theta}\in\mathbb{R}^{2p\times d_{\mathrm{model}}}\).

\noindent\textbf{Graph--parameter fusion.}
We fuse the parameter embeddings $H_\theta\in\mathbb{R}^{2p\times d_{\mathrm{model}}}$
with the graph-node embeddings
$X_G\in\mathbb{R}^{n\times d_{\mathrm{model}}}$
through multi-head cross-attention
\citep{vaswani_2017_attention}. Parameter embeddings provide the queries \(Q\), while graph embeddings provide the keys \(K\) and values \(V\). For attention head $a$, we compute
\begin{equation}
Q_a=H_\theta W_a^Q+\kappa_a^Q,\qquad
K_a=X_GW_a^K+\kappa_a^K,\qquad
V_a=X_GW_a^V+\kappa_a^V,
\end{equation}

where \(W\) and \(\kappa\) denote learned weight matrices and bias vectors, respectively. Each attention head has dimension $d_h=d_{\mathrm{model}}/N_{\mathrm{head}},$ where $N_{\mathrm{head}}$ is the number of attention heads. The cross attention output of attention head \(a\) is
\begin{equation}
O_a=
\operatorname{softmax}\!\left(
\frac{Q_aK_a^\top}{\sqrt{d_h}}
\right)V_a.
\end{equation}

Each parameter token therefore receives a weighted sum of graph information, with weights determined by its query and the node keys. The outputs of all attention heads are concatenated and projected back to the latent space dimension.

\begin{equation}
O=\operatorname{Concat}(O_1,\ldots,O_{N_{\mathrm{head}}})W^O + \kappa^O.
\end{equation}

A residual connection and layer normalization \citep{ba_2016_layernorm} produce
the fused representation \(H_{\mathrm{fused}}
=\operatorname{LayerNorm}(H_\theta+O)
\in\mathbb{R}^{2p\times d_{\mathrm{model}}}\). 
Permuting the graph nodes jointly reorders the keys and values without changing the cross-attention output. Consequently, the fused representation is invariant under qubit relabeling.

\noindent\textbf{Transformer.} The graph-conditioned parameter embeddings are processed by a Transformer encoder \citep{vaswani_2017_attention}. Multi-head self-attention allows each token to attend to all cost and mixer parameter tokens, modeling dependencies across circuit layers. Each encoder layer combines self-attention with a position-wise feed-forward network comprising 2 linear layers separated by a ReLU activation. Layer normalization precedes each sublayer, with residual connections and dropout used throughout the encoder. The Transformer preserves the number and dimension of the tokens, producing \(H_{\mathrm{out}}\in\mathbb{R}^{2p\times d_{\mathrm{model}}}\).

\noindent\textbf{Matrix reconstruction.}
A shared learned linear map projects each output token into
\(T+1\) values. Stacking the first \(T\) values from all \(2p\) tokens gives a factor matrix $L\in\mathbb{R}^{2p\times T}$.
The remaining value from each token forms
$z\in\mathbb{R}^{2p}$, which determines a positive diagonal through \(q_i=\operatorname{softplus}(z_i)+\epsilon\), where \(\epsilon>0\) is a small numerical floor. We construct the matrix \(F'=LL^\top+\operatorname{diag}(q)\). Since \(LL^\top\) is positive semidefinite and each \(q_i>0\), \(F'\) is positive definite.  We normalize \(F'\) to have a mean eigenvalue of 1 to yield the prediction \(\widehat{S}\), consistent with the learning target:
\begin{equation}
\widehat S=\frac{mF'}{\operatorname{tr}(F')}, \qquad S=\frac{mF}{\operatorname{tr}(F)},\qquad m=2p.
\end{equation}

With a fixed factor width \(T\), the shared output head produces 1 factor row and 1 diagonal entry per parameter token. Consequently, an input of \(2p\) tokens directly yields a \(2p\times2p\) matrix across variational circuit depths and is not limited to the depths used during training. At an unseen intermediate depth, the normalization scale \(\gamma_{\mathrm{RMS}}(p)\) is linearly interpolated between the corresponding training depth values.

\subsection{Training objectives}
Each training sample provides a Hamiltonian, QAOA parameter vector, a normalized QFIM target \(S\), and the corresponding energy gradient \(g\).  The loss function combines 7 loss terms: 2 cosine losses measure agreement between the predicted and reference matrices over all entries and off-diagonal entries, respectively; 4 additional terms measure directional and magnitude errors in the preconditioned vectors, evaluated separately for unit-normalized Gaussian probes and the unit-normalized energy gradient; a spectral loss further encourages agreement between the eigenvalues of the regularized matrices. We use 4 unit-normalized Gaussian probes and the unit-normalized saved energy gradient to supervise the preconditioned vectors. Appendix~\ref{app:training_objective} gives the complete loss function.

\subsection{Application to QNG}
\label{sec:application_qng}
At optimization step \(t\), the model predicts $\widehat S_t$ from the Hamiltonian and current QAOA parameters. We evaluate the energy gradient separately and compute the preconditioned gradient \(\widehat a_t\). We then incorporate momentum \(\mu\) and normalize the resulting direction to a fixed Euclidean step length \(r\) :
\begin{equation}
\begin{aligned}
\widehat a_t&=(\widehat S_t+\alpha I)^{-1}\nabla_\theta E(\theta_t),\\
v_t&=\mu v_{t-1}+ \widehat a_t,\\
\theta_{t+1}&=\theta_t-r\frac{v_t}{\|v_t\|_2}.
\end{aligned}
\end{equation}
Here \(v\) is the momentum vector initialized from 0. Setting $\mu=0$ removes momentum. We refer to this use of the predicted geometry as Neural QNG.

\section{Experimental setup}
All optimization experiments use exact statevector energy evaluations, except for the finite-shot comparison of selected optimizers after hyperparameter tuning.

\subsection{Dataset generation and model training} We generate 1,896 Hamiltonian instances at each depth $p=10, 20$ across system sizes $n=6,8,10$. We consider 3 graph topologies, namely complete, connected random 3-regular, and conditioned Erd\H{o}s--R\'enyi (ER) graphs, combined with 4 coefficient sampling laws: (A) $J_{ij},h_i\sim U[-1,1]$; (B) $J_{ij}\sim U[-1,1]$, $h_i=0$; (C) $J_{ij}\sim U[0,1]$, $h_i=0$; and (D) $J_{ij}=1$, $h_i=0$. Here \(U\) denotes the uniform distribution. Omitting complete graphs with law D leaves 11 combinations of graph topology and coefficient distribution. Table~\ref{tab:training_hamiltonians} in Appendix~\ref{app:training_data} summarizes the Hamiltonian distribution.

For each Hamiltonian, we generate 3 scrambled Sobol parameter vectors and 1 TQA initialization vector. For 400 Hamiltonians per depth, we run Adam, exact QNG with \(\alpha=0.05\), and exact QNG with \(\alpha=0.1\) from both unperturbed and perturbed TQA initializations. We save 8 checkpoints from each of the 6 trajectories per Hamiltonian. This yields 26,784 QFIM labels per depth. We partition the Hamiltonians into training, validation and test sets in an approximate ratio of \(8:1:1\). All parameter vectors associated with the same Hamiltonian belong to the same split. Table~\ref{tab:training_sampling} in Appendix~\ref{app:training_data} provides the parameter sampling details.

The model comprises 3 GINE layers and 3 Transformer encoder layers, with 3,044,649 trainable parameters in total. We jointly train the model on data from both circuit depths using AdamW \citep{loshchilov_2019_adamw} for 80 epochs, repeating training with 3 different random seeds. We select the checkpoint with the lowest validation score, computed without the spectral loss. Appendix~\ref{app:implementation} provides the detailed model configuration and training protocol.

\noindent\textbf{Averaging procedure.} We compute geometry and one-step scores for each Hamiltonian--parameter pair and multi-step optimization metrics for each trajectory. Where applicable, we first average scores over the 3 training seeds. For geometry and one-step evaluations, we then average over parameter vectors within each Hamiltonian, separately for Sobol and TQA/optimization vectors. Finally, we average over Hamiltonians within each experimental setting.

\subsection{Geometry evaluation}

We first evaluate the accuracy of normalized QFIM prediction and the resulting preconditioned vectors. Following training at system sizes \(n=6,8,10\), we evaluate the model at unseen sizes \(n=12,14,16,18\) for both training depths \(p=10,20\), covering the same 11 combinations of graph topology and coefficient distribution. Each Hamiltonian is evaluated using 2 categories of QAOA parameter vectors. The first comprises 3 Sobol vectors; the second comprises the TQA initialization and the parameter vectors obtained after 3 updates of Adam and 3 updates of exact QNG, each starting from that initialization.

For each Hamiltonian and QAOA parameter vector, we compare the predicted matrix with the exact normalized QFIM using cosine similarity between their flattened entries. We also compare the vectors obtained by preconditioning the same input with the predicted and exact matrices using \(\alpha=0.05\) in both solves. We report the mean cosine similarity over 4 unit-normalized Gaussian probes and the cosine similarity for the energy gradient separately.

The comparison matrices include block-diagonal (keep \(2\times2\) block along the diagonal) and diagonal approximations of the exact normalized QFIM, the training mean matrix (averaged from training data at each depth),  identity matrix, and a random PSD matrix (preserving the predicted eigenvalues but randomized eigenvectors).  We additionally evaluate 3 architectural ablations: removing the Transformer encoder, RWSE, and Hamiltonian graph information, individually. Table~\ref{tab:geometry_setup} summarizes the geometry evaluation settings.

\subsection{One-step and multi-step optimization with fixed hyperparameters}
\label{sec:fixed_optimization}
\noindent\textbf{One-step optimization.}
We next investigate how accurately predicted geometry translates into immediate energy reduction. We compare Neural QNG with full, block-diagonal and diagonal exact QNG, as well as the training-mean, identity and random PSD preconditioners. We define the normalized solution quality \(s(\theta)\) and one-step gain \(\Delta s\) by

\begin{equation}
s(\theta)=\frac{E_{\max}-E(\theta)}{E_{\max}-E_{\min}},
\qquad \Delta s=s(\theta_{t+1})-s(\theta_t),
\end{equation}

where \(E_{\max}\) and \(E_{\min}\) are the extremal eigenvalues of \(H_C\). We reuse the Hamiltonian--parameter pairs from geometry evaluation.  For each pair, all methods use the same initial parameter vector and exact energy gradient, with a fixed Euclidean step length \(r=0.03\), regularization \(\alpha=0.05\), and zero momentum.

\noindent\textbf{Multi-step optimization.} We further assess optimization performance over successive updates under a fixed quantum evaluation budget without tuning hyperparameters. At each circuit depth, we select 40 Hamiltonians from the geometry evaluation, with 20 instances at each of \(n=12,14\). All methods start from the same TQA initialization for each Hamiltonian and subsequently follow their own optimization trajectories.  We use the same comparison methods and fixed update settings as in the one-step evaluation.  Table~\ref{tab:fixed_hyper_setup} summarizes both experiments.

Let \(s_{\mathrm{best}}(N)\) denote the highest solution quality found by the optimizer within the first \(N\) quantum evaluations. For a budget of \(B=2{,}000\), we report the normalized area under the best-so-far curve (AUC), \(B^{-1}\sum_{N=1}^{B}s_{\mathrm{best}}(N)\), and the returned solution quality \(s_{\mathrm{best}}(B)\). The AUC rewards earlier improvements.

If the remaining budget is insufficient to complete another update, the best score is held constant for the remaining evaluations. Table~\ref{tab:quantum_cost} details the quantum evaluation costs for each optimization method. 

\subsection{Optimization with tuned hyperparameters} 
\noindent\textbf{Noiseless evaluations.} We next assess whether Neural QNG is competitive with other optimizers after method-specific hyperparameter tuning. We evaluate complete-graph spin-glass instances (\(J_{ij}, h_i\sim U[-1,1]\)) and unweighted 3-regular Max-Cut problem (\(J_{ij}=1, h_i=0\)) at $n=16,18$ and $p=10,20$. These combinations yield 8 problem settings. Each problem setting uses 20 seeds for generating tuning Hamiltonians, and 40 held-out seeds for generating evaluation Hamiltonians, with a common TQA initialization across optimizers for each instance. The same Hamiltonians are reused across depths, with depth-specific initial parameter vectors.  We maintain the budget of 2,000 quantum evaluations. Table~\ref{tab:tuned_optimization_setup} summarizes the experimental settings.

Neural QNG is compared with 11 baselines, including COBYLA \citep{powell_1994_cobyla}, L-BFGS-B \citep{byrd_1995_lbfgsb}, Adam \citep{kingma_ba_2015_adam}, SGD with momentum, RMSprop, SPSA \citep{spall_1992_spsa}, QN-SPSA \citep{arxiv_2103_09232}, identity with momentum (using a fixed Euclidean step length), and full, block-diagonal and diagonal exact QNG with momentum. 

For each problem setting, we conduct 32 hyperparameter search trials per tuned optimizer using the Tree-structured Parzen Estimator (TPE), including 12 initial random trials \citep{bergstra_2011_tpe,akiba_2019_optuna}. We conduct multi-objective hyperparameter optimization using mean normalized AUC and mean returned solution quality. For each tuned optimizer and problem setting, we select the configuration with the highest mean normalized AUC. Table~\ref{tab:hpo_ranges} specifies the hyperparameter search spaces.

We additionally evaluate block-diagonal and diagonal projections of the predicted matrix and a variant without momentum, using the hyperparameters selected for the full Neural QNG model. We compute paired 95\% percentile-bootstrap confidence intervals for differences in mean normalized AUC and returned solution quality using 10,000 resamples of matched Hamiltonian results \citep{efron_tibshirani_1993_bootstrap}.

\noindent\textbf{Finite-shot evaluation.} We further evaluate the 3 optimizers with the highest overall mean normalized AUC in the noiseless experiments, using the same evaluation Hamiltonians and previously selected hyperparameters. We consider 2,048 and 8,192 shots per energy evaluation under the same budget of 2,000 quantum evaluations. Gradient-based methods use central finite differences with an increment of \(0.05\). The optimizers use only finite-shot energy estimates, while exact statevector energies at the selected QAOA parameter vectors are used solely to report normalized AUC and returned solution quality.

\subsection{Evaluation at unseen circuit depth}
In order to evaluate our model's performance at unseen intermediate depth, at $p=15$, we evaluate geometry prediction and multi-step optimization with fixed hyperparameters using the trained frozen model. The cost-angle normalization scale is \(\gamma_{\text{RMS}}(15) = [\gamma_{\text{RMS}}(10) + \gamma_{\text{RMS}}(20)]/2\). We sample Hamiltonians from the 5 Hamiltonian families specified for fixed hyperparameter multi-step optimization in Table~\ref{tab:fixed_hyper_setup}. Table~\ref{tab:p15_setup} summarizes both evaluations.

\section{Results and discussion}

\subsection{Geometry prediction across system sizes}
\begin{figure}[tpbh]
\centering
\includegraphics[width=0.92\linewidth]{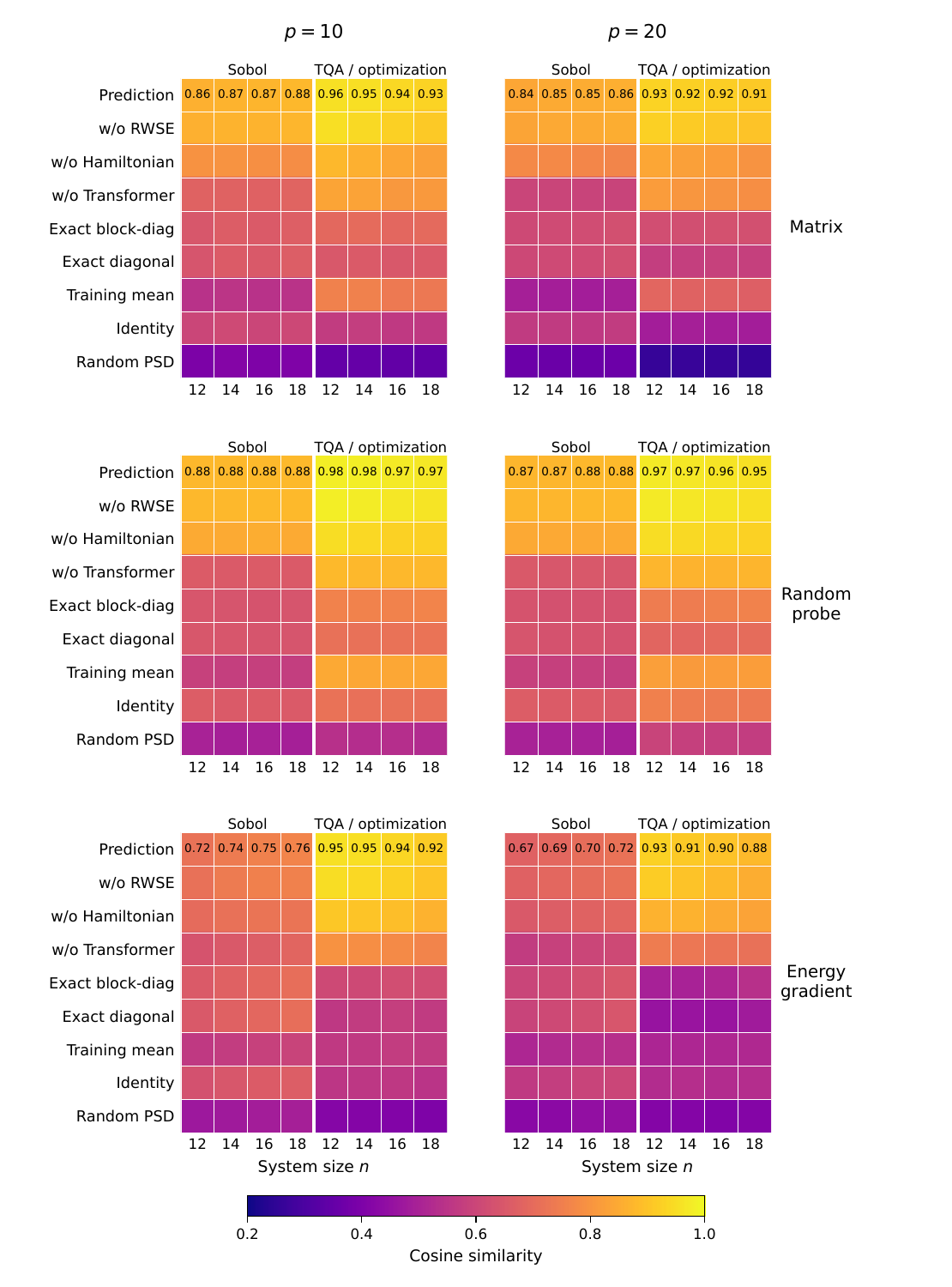}
\caption{Geometry prediction at unseen system sizes. Rows show cosine similarity for matrix, preconditioned random probes and preconditioned energy gradients; columns distinguish depths. Each plot separates Sobol and TQA/optimization vectors. The full exact normalized QFIM serves as the reference, with \(\alpha=0.05\) for vector preconditioning. Numerical annotations indicate the highest mean score.}
\label{fig:geometry}
\end{figure}

The model trained on $n=6,8,10$ transfers to $n=12,14,16,18$ at both training depths (Fig.~\ref{fig:geometry}). At TQA and optimization-derived parameter vectors, mean matrix cosine similarity ranges from $0.9123$ to $0.9557$, alignment of preconditioned Gaussian probe ranges from $0.9535$ to $0.9811$, and alignment of preconditioned energy gradients ranges from \(0.8782\) to \(0.9548\). Agreement is consistently higher in this parameter region than at Sobol points.

Across all 8 size--depth combinations and both parameter categories, the proposed model outperforms the block-diagonal and diagonal approximations of the exact QFIM, training mean, identity and spectrum-preserving random PSD matrix on all 3 mean scores. The comparison with random PSD matrices highlights the importance of the learned eigenvector structure.  Removing the Transformer, Hamiltonian graph or RWSE also reduces every mean score, although these ablations differ in model capacity.

At TQA and optimization-derived parameter vectors, all 3 scores decrease with increasing system size and are lower at \(p=20\) than at \(p=10\). At Sobol points, matrix cosine similarity and preconditioned-gradient alignment increase modestly with system size. However, preconditioned-gradient alignment remains comparatively low, ranging from \(0.6728\) to \(0.7609\).

Appendix~\ref{qfim_compare} provides visual comparisons between the exact and predicted normalized QFIMs.

\subsection{Optimization with fixed hyperparameters}
\begin{figure}[htbp]
\centering
\begin{subfigure}{0.99\linewidth}
\centering
\includegraphics[width=\linewidth]{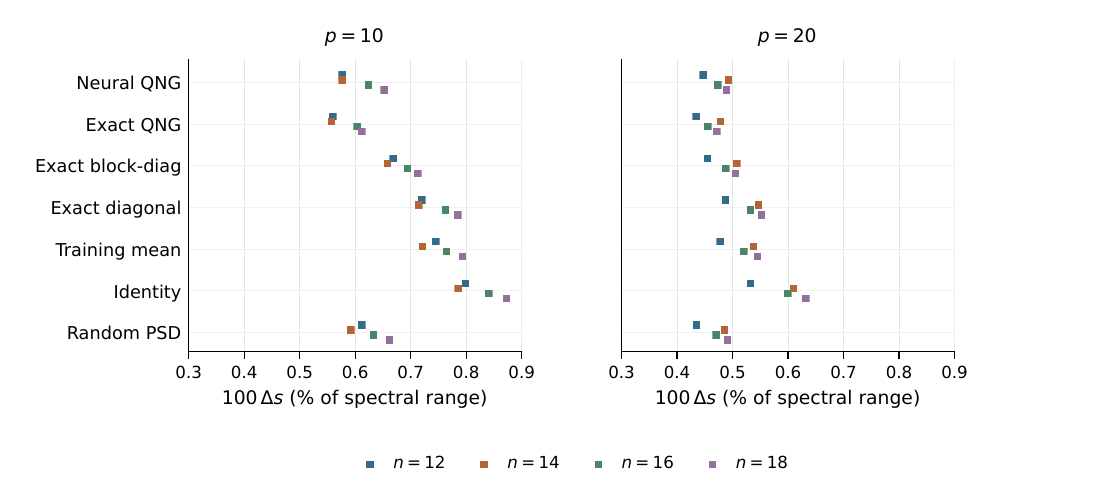}
\caption{One-step optimization.}
\label{fig:one_step_optimizer}
\end{subfigure}
\par\smallskip
\begin{subfigure}{0.99\linewidth}
\centering
\includegraphics[width=\linewidth]{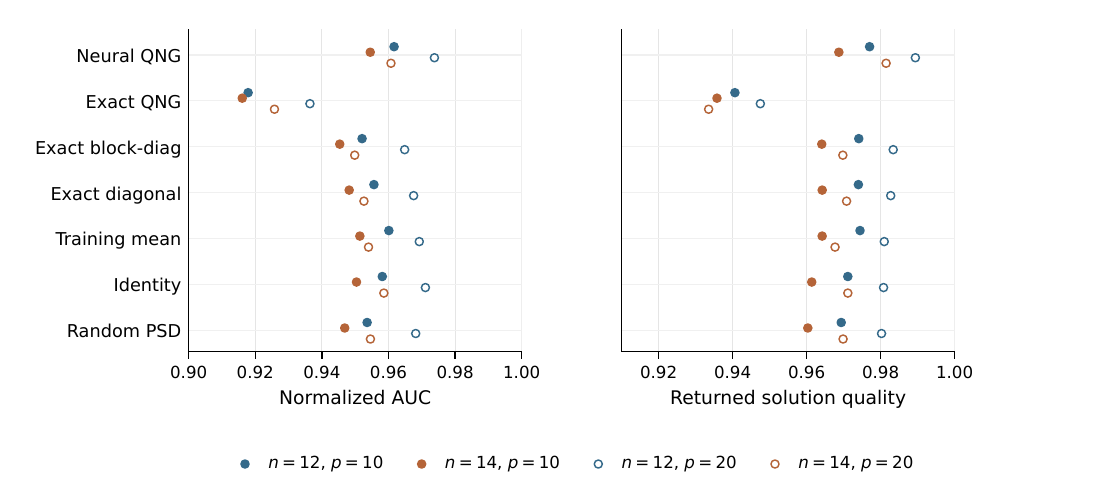}
\caption{Multi-step optimization.}
\label{fig:fixed_budget}
\end{subfigure}
\caption{Optimization with fixed hyperparameters. (a) Mean one-step gain \(100\Delta s\) at TQA and optimization-derived parameter vectors. (b) Mean normalized AUC and returned solution quality under a budget of 2,000 quantum evaluations.}
\label{fig:fixed_optimization_results}
\end{figure}

Higher geometric accuracy does not necessarily translate into greater one-step energy reduction (Fig.~\ref{fig:fixed_optimization_results}). At TQA and optimization-derived parameter vectors, identity achieves the largest mean improvement at every evaluated system size and circuit depth. Neural QNG achieves a larger mean improvement than full exact QNG but a smaller improvement than block-diagonal and diagonal exact QNG. Accurate geometry therefore does not guarantee the largest immediate decrease at a fixed Euclidean step length.

Over multiple updates under the budget of 2,000 quantum evaluations, Neural QNG achieves higher mean normalized AUC and returned solution quality than all 6 comparison methods in each of the 4 size--depth combinations. In particular, Neural QNG outperforms identity despite both methods completing the same number of updates. The comparison with exact QNG also reflects the cost of QFIM acquisition. Full exact QNG completes only 7 and 2 updates at \(p=10,20\), respectively, compared with 48 and 24 for Neural QNG.

\subsection{Optimization with tuned hyperparameters}
\begin{figure}[htbp]
\centering
\includegraphics[width=0.85\linewidth]{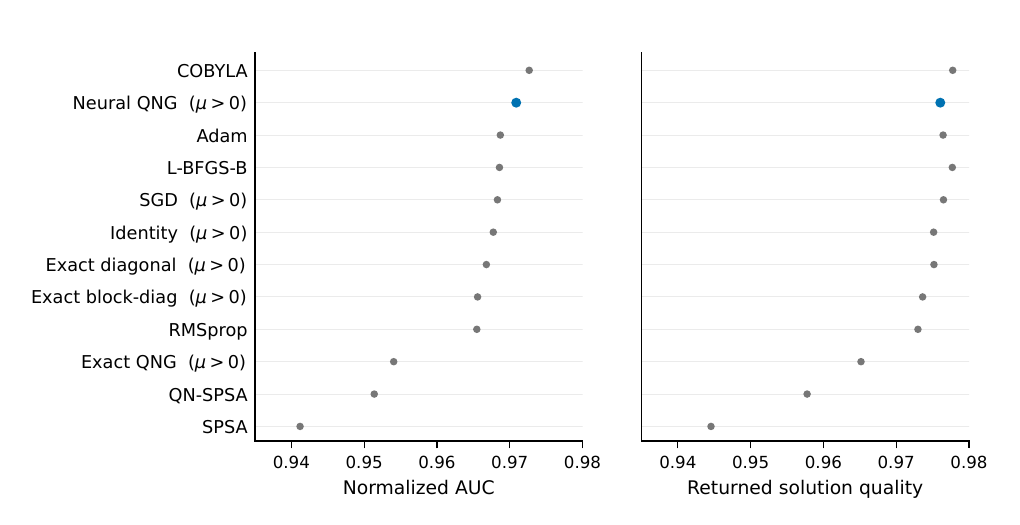}
\caption{Optimization performance after hyperparameter tuning under a budget of 2,000 quantum evaluations. Normalized AUC and returned solution quality are averaged equally over 8 problem settings, each comprising 40 evaluation Hamiltonians.}
\label{fig:tuned_leaderboard}
\end{figure}

\noindent\textbf{Noiseless evaluation.}
When averaged equally over the 8 problem settings, Neural QNG with momentum ranks second among 12 optimizers in normalized AUC (\(0.9709\)) and fifth in returned solution quality. COBYLA ranks first on both metrics, with AUC $0.9727$ (Fig.~\ref{fig:tuned_leaderboard}). Neural QNG outperforms all 3 exact QNG variants on both overall metrics, although its performance varies across problem settings. It ranks first in mean normalized AUC on both complete-graph spin-glass settings at \(p=20\) and second on all 4 Max-Cut settings. On complete-graph spin-glass instances at \(p=10\), it ranks fifth at \(n=16\) and seventh at \(n=18\) (Appendix Fig.~\ref{fig:tuned_paired_auc}).

Neural QNG achieves higher mean normalized AUC than Adam in 6 of 8 problem settings and lower mean normalized AUC in the 2 complete-graph settings at \(p=10\). All paired 95\% bootstrap confidence intervals for these differences exclude 0. Although Neural QNG achieves higher mean normalized AUC than COBYLA on both complete-graph settings at \(p=20\), the corresponding confidence intervals include 0 (Appendix Fig.~\ref{fig:tuned_paired_auc}).

Using the hyperparameters selected for the full model, Neural QNG with momentum achieves small improvements in both overall metrics over its block-diagonal and diagonal projections and its variant without momentum (Appendix Fig.~\ref{fig:structure_momentum}). Overall, Neural QNG demonstrates competitive performance in accumulated optimization progress, with no consistent advantage in returned solution quality. The mean optimization trajectories are provided in Appendix~\ref{noiseless_evaluation}.

\begin{figure}[htbp]
\centering
\includegraphics[width=0.85\linewidth]{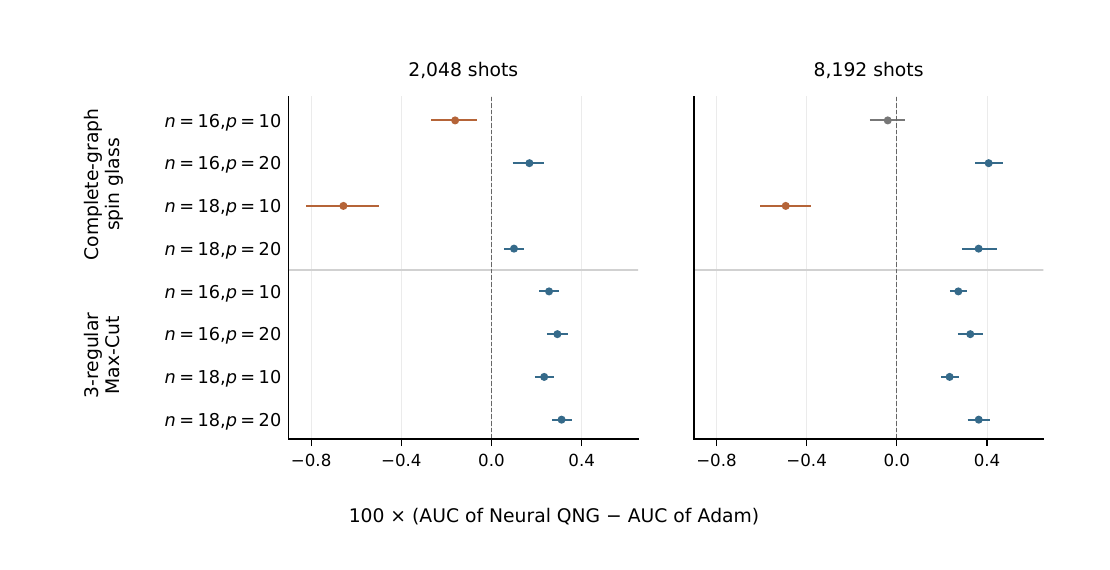}
\caption{Finite-shot normalized AUC differences between Neural QNG and Adam. Dots represent \(100\) times the mean paired difference across 40 Hamiltonians per setting. Horizontal bars indicate paired 95\% percentile-bootstrap confidence intervals from 10,000 resamples. Blue, orange and gray indicate intervals entirely above, entirely below and including 0, respectively. Positive differences favor Neural QNG.}
\label{fig:shots_auc}
\end{figure}

\noindent\textbf{Finite-shot evaluation.}
Among the 3 optimizers selected from the noiseless evaluation, Neural QNG achieves the highest overall mean normalized AUC at both shot counts. Neural QNG achieved higher mean AUC than Adam in 6 of 8 settings at each shot count. The 2 exceptions were the complete-graph spin-glass settings at $p=10$ (Fig.~\ref{fig:shots_auc}). They achieve similar returned solution quality: Adam performs slightly better at 2,048 shots, while their overall means differ by less than \(10^{-4}\) at 8,192 shots. 

COBYLA exhibits limited performance under finite-shot evaluation. Averaged over the 8 settings, its solution quality increases from \(0.9352\) at initialization to \(0.9390\) and \(0.9421\) at 2,048 and 8,192 shots, respectively. All finite-shot COBYLA runs terminated well before running out of available evaluations. Appendix~\ref{shot-based-sim} therefore shows trajectories for Neural QNG and Adam only.

\subsection{Generalization to an unseen circuit depth}
\begin{figure}[tbp]
\centering
\begin{subfigure}{0.9\linewidth}
\centering
\includegraphics[width=\linewidth]{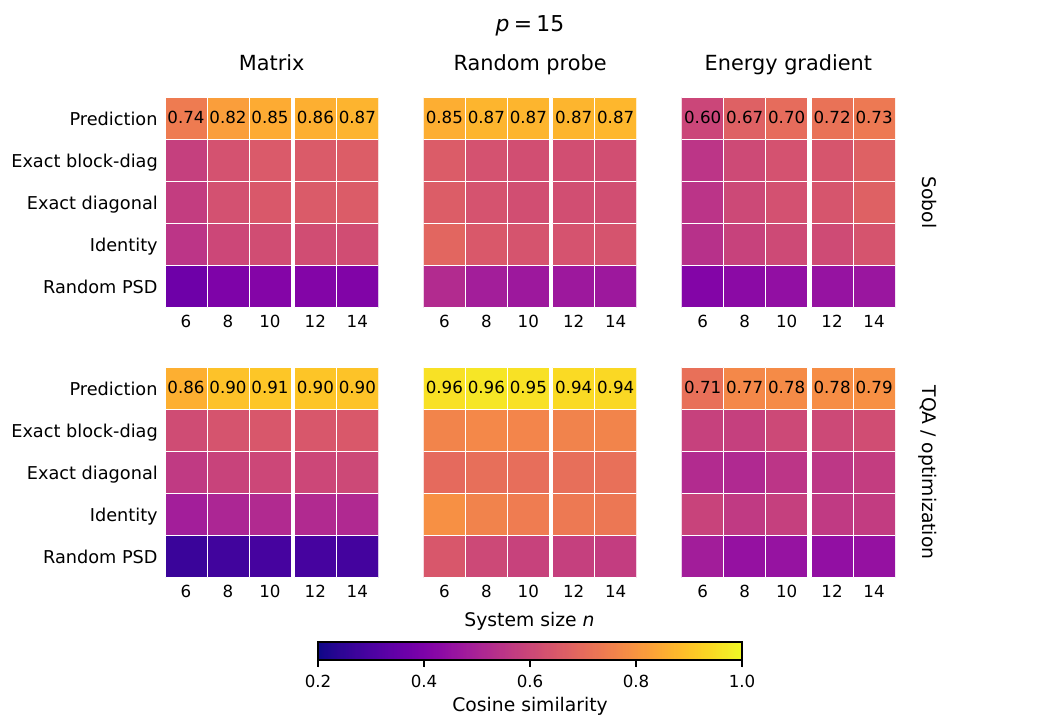}
\caption{Geometry prediction at \(p=15\).}
\label{fig:unseen_depth_geometry}
\end{subfigure}
\par\smallskip
\begin{subfigure}{0.85\linewidth}
\centering
\includegraphics[width=\linewidth]{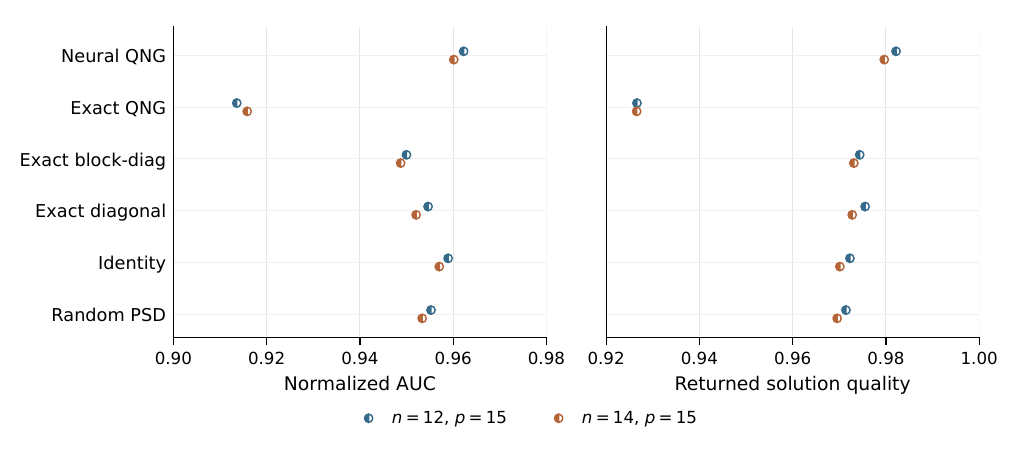}
\caption{Multi-step optimization at \(p=15\).}
\label{fig:unseen_depth_budget}
\end{subfigure}
\caption{Generalization to the unseen circuit depth \(p=15\). (a) Geometry prediction on 490 Hamiltonians at familiar system sizes and 400 at unseen system sizes. Scores are averaged separately over 3 Sobol and 3 TQA/optimization parameter vectors per Hamiltonian. (b) Mean normalized AUC and returned solution quality over 20 Hamiltonians per size, starting from perturbed TQA initializations.}
\label{fig:unseen_depth_results}
\end{figure}

\noindent\textbf{Geometry evaluation.} At $p=15$,  the proposed model achieves higher mean matrix cosine similarity, preconditioned random-probe alignment and preconditioned-gradient alignment than the block-diagonal and diagonal approximations of the exact QFIM, identity and random PSD at every evaluated system size, for both Sobol and TQA/optimization parameter vectors (Fig.~\ref{fig:unseen_depth_geometry}). At TQA and optimization-derived parameter vectors, mean matrix cosine similarity reaches \(0.9003\) and \(0.8994\) at \(n=12\) and \(14\), respectively. These results demonstrate simultaneous transfer to an unseen circuit depth and larger system sizes without retraining.

\noindent\textbf{Multi-step optimization.} Under the 2,000 evaluation budget, Neural QNG achieves higher mean normalized AUC and returned solution quality than all 5 comparison methods at both system sizes (Fig.~\ref{fig:unseen_depth_budget}). Neural QNG, identity and random PSD each complete 32 updates, compared with 3, 18 and 21 updates for full, block-diagonal and diagonal exact QNG, respectively.

\section{Conclusion}

We demonstrate that a unified neural model can learn normalized QAOA geometry across circuit depths and transfer to larger system sizes. Trained on systems of up to 10 qubits at depths \(p=10,20\), the model generalizes to systems of up to 18 qubits at the training depths and up to 14 qubits at the unseen intermediate depth \(p=15\).

Geometric accuracy does not necessarily translate into greater immediate energy reduction at a fixed Euclidean step length. Nevertheless, over successive updates, Neural QNG outperforms all baselines including the identity matrix in both mean normalized AUC and returned solution quality across all evaluated settings with fixed hyperparameters. Avoiding online QFIM acquisition also permits more updates than exact QNG within the same evaluation budget.

After hyperparameter tuning, Neural QNG ranks second among 12 optimizers in overall mean normalized AUC and fifth in returned solution quality across the 8 problem settings. Under finite-shot evaluation, Neural QNG achieves higher mean normalized AUC than Adam in 6 of 8 settings at both shot counts, while their returned solution qualities remain comparable.

The scope of these findings is limited by the evaluated Hamiltonian distributions, system sizes and circuit depths. The model predicts normalized geometry without recovering its absolute scale. The unseen-depth experiment demonstrates interpolation only, while generalization beyond the training-depth range remains unexplored. Resource comparisons follow the specified logical quantum evaluation costs and do not directly measure hardware execution time.

The main contribution of this work is the demonstration of transferable quantum information geometry prediction for QAOA. Further research is needed to understand when accurate geometry predictions translate into improved optimization performance. Beyond QAOA, a potentially important question is whether quantum geometry learned on small systems can transfer to larger systems in other variational quantum algorithms. In particular, variational quantum eigensolvers (VQEs) employing structured ans\"atze with shared parameters may provide a natural setting for investigating such transfer and reducing the cost of quantum information geometry estimation.
\clearpage

\hypertarget{draft-appendix}{}
\appendix
\section*{Appendices}
\pdfbookmark[0]{Appendices}{appendices}

\section{Training data}
\label{app:training_data}

\begin{table}[htbp]
\centering
\caption{Distribution of Hamiltonian instances at each training depth. Coefficients under laws A--C are sampled independently at each depth, while Hamiltonians under law D are shared across depths. For law D, graphs are sampled without isomorphic duplicates. For ER graphs, the edge probability cycles through \(0.3,0.5,0.7\) for laws A--C and is fixed at \(0.5\) for law D. All graphs are connected, and ER graphs are additionally conditioned to be neither complete nor 3-regular. The training, validation and test sets contain 1,518, 189 and 189 Hamiltonians per depth, respectively, approximately corresponding to the ratio \(8:1:1\).}
\label{tab:training_hamiltonians}
\small
\begin{tabular}{@{}lp{0.34\linewidth}lrrr@{}}
\toprule
Law & Coefficients & Topology & $n=6$ & $n=8$ & $n=10$ \\
\midrule
A & $J_{ij},h_i\sim U[-1,1]$ & Complete & 80 & 120 & 160 \\
  & & ER & 80 & 120 & 160 \\
  & & 3-regular & 80 & 120 & 160 \\
\midrule
B & $J_{ij}\sim U[-1,1]$, $h_i=0$ & Complete & 27 & 40 & 53 \\
  & & ER & 27 & 40 & 53 \\
  & & 3-regular & 27 & 40 & 53 \\
\midrule
C & $J_{ij}\sim U[0,1]$, $h_i=0$ & Complete & 27 & 40 & 53 \\
  & & ER & 27 & 40 & 53 \\
  & & 3-regular & 27 & 40 & 53 \\
\midrule
D & $J_{ij}=1$, $h_i=0$ & ER & 10 & 20 & 40 \\
  & & 3-regular & 2 & 5 & 19 \\
\midrule
\multicolumn{3}{l}{Total per system size} & 414 & 625 & 857 \\

\bottomrule
\end{tabular}
\end{table}

\begin{table}[htbp]
\centering
\caption{QAOA parameter sampling and supervision data at each training depth. The TQA initialization follows the schedule \(\gamma_\ell=\Delta t\,\ell/p\) and \(\beta_\ell=-\Delta t(1-\ell/p)\), where \(\ell=1,\ldots,p\) and \(\Delta t\) is the time step. }
\label{tab:training_sampling}
\small
\begin{tabular}{@{}p{0.35\linewidth}p{\dimexpr0.65\linewidth-2\tabcolsep\relax}@{}}
\toprule
Setting & Value \\
\midrule
Parameter vectors per Hamiltonian & 3 Sobol vectors and 1 TQA vector \\
Sobol sampling range & \(\gamma\in[-1,1]\), \(\beta\in[-\pi/2,\pi/2]\) \\
Hamiltonians with trajectories & 400 \\
Trajectory initializations & TQA initialization, with and without Gaussian noise  \(\mathcal{N}(0,0.01^2)\) \\
TQA time step \(\Delta t\) & 0.4 for laws A--B and 0.75 for laws C--D \\
Trajectory optimization methods & Adam and exact QNG with \(\alpha\in\{0.05,0.1\}\) \\
Checkpoints per trajectory  & 8 (exclude the initialization point) \\
Adam learning rate & \(0.03\) at \(p=10\) and \(0.01\) at \(p=20\) \\
Exact QNG step radius & \(0.05\) at \(p=10\) and \(0.03\) at \(p=20\) \\
\midrule
QFIM--gradient pairs per depth & 26,784 \\
Training, validation and test pairs & 21,144, 2,964 and 2,676, respectively \\
\bottomrule
\end{tabular}
\end{table}

\clearpage
\section{Model configuration and training protocol}
\label{app:implementation}

\begin{table}[htbp]
\centering
\caption{Model configuration and training settings. We train a unified model on both \(p=10\) and \(p=20\) dataset. Each minibatch contains samples from a single circuit depth, alternating between \(p=10\) and \(p=20\). Within each depth, regularization parameter $\alpha$ alternates between $0.05$ and $0.1$ on successive minibatches. Model weight selection uses the validation objective without the spectral term, averaged equally over both regularization values and circuit depths.}
\label{tab:training_protocol}
\small
\begin{tabular}{@{}p{0.35\linewidth}p{0.40\linewidth}@{}}
\toprule
Setting & Value \\
\midrule
GINE layers & 3 \\
Transformer layers & 3\\
RWSE walk length & $1,\ldots,8$ \\
Factor width \(T\) & 40 \\
\(p_{\max}\) & 20 \\
\(\epsilon\) (numerical floor) & \(10^{-8}\) \\
Embedding dimension \(d_\text{model}\) & 256 \\
Attention heads & 8 \\
Transformer feed-forward width & 1024 \\
Number of training seeds & 3 \\
Epochs & 80 \\
Batch size & 64 \\
Dropout & $0.1$ \\
Optimizer & AdamW \\
Weight decay & $10^{-4}$ \\
Gradient norm clipping threshold & $1$ \\
Learning rate warmup (5 epochs) &  $2\times10^{-4}$ to $10^{-3}$ \\
Learning rate decay &  Cosine decay \\

\addlinespace
\midrule
Model & Parameters used in prediction \\
\midrule

Full model & 3,044,649 \\
Without Transformer & 675,369 \\
Without RWSE & 3,042,601  \\
Without Hamiltonian graph & 2,382,889  \\
\bottomrule
\end{tabular}
\end{table}

\clearpage
\section{Training objective}
\label{app:training_objective}

Let $a{(b)}$ and $\widehat a{(b)}$ denote preconditioned vectors obtained by solving the regularized linear system described in Section~\ref{sec:application_qng} with input \(b\) using the reference and predicted matrices, respectively. Let \(\cos(\cdot,\cdot)\) denote cosine similarity between vectors or flattened matrices. We denote by \(S_{\mathrm{off\text{-}diag}}\) and \(\widehat S_{\mathrm{off\text{-}diag}}\) the corresponding matrices with their diagonal entries set to 0. The individual loss terms are

\begin{align}
\mathcal L_{\mathrm{matrix}}&=1-\cos(\widehat S,S),\\
\mathcal L_{\mathrm{off\text{-}diag}}&=1-\cos(\widehat S_\mathrm{off\text{-}diag},S_\mathrm{off\text{-}diag}),\\
\mathcal L_{\mathrm{dir}}(b)&=1-\cos(\widehat a(b),a(b)),\\
\mathcal L_{\mathrm{mag}}(b)&=\rho\!\left(\log\|\widehat a(b)\|_2-\log\|a(b)\|_2\right),\\
\mathcal L_{\mathrm{spec}}&=\frac{1}{m}\sum_{j=1}^{m}\rho\!\left[\log(\widehat\lambda_j + \alpha)-\log(\lambda_j + \alpha)\right].
\end{align}

The first two terms measure agreement in the full and off-diagonal matrix structures, respectively.  The direction and magnitude losses ($\mathcal L_{\mathrm{dir}}(b)$ and $\mathcal L_{\mathrm{mag}}(b)$) compare the orientations and logarithmic norms of the preconditioned vectors. $\rho$ is the Smooth L1 loss, defined as $\rho(x)=x^2/2$ for $|x|<1$ and $|x|-1/2$ otherwise. The spectral loss \(\mathcal{L}_{\mathrm{spec}}\) compares the logarithms of the regularized eigenvalues, where \(\widehat\lambda_j\) and \(\lambda_j\) are the eigenvalues of \(\widehat S\) and \(S\), respectively, sorted in ascending order. 

For each training sample, we independently draw 4 unit-normalized Gaussian probes \(b_1,\ldots,b_4\) and use the normalized energy gradient \(\bar g=g/\|g\|_2\). The complete per-sample training objective is

\begin{equation}
\begin{aligned}
\mathcal L={}&0.5\mathcal L_{\mathrm{matrix}}+0.5\mathcal L_{\mathrm{off\text{-}diag}}\\
&+\frac14\sum_{j=1}^{4}\left[\mathcal L_{\mathrm{dir}}(b_j)+0.1\mathcal L_{\mathrm{mag}}(b_j)\right]\\
&+3\mathcal L_{\mathrm{dir}}(\bar g)+0.3\mathcal L_{\mathrm{mag}}(\bar g)+0.1\mathcal L_{\mathrm{spec}}.
\end{aligned}
\end{equation}
For numerical stability, all logarithm arguments are bounded below by \(10^{-12}\).

\clearpage
\section{Experimental setup}
\begin{table}[!htbp]
\centering
\caption{Geometry evaluation at the training depths. The sampling procedure specifies how Hamiltonians and QAOA parameter vectors are selected for geometry evaluation and one-step optimization.}
\label{tab:geometry_setup}
\small
\begin{tabular}{@{}p{0.32\linewidth}p{\dimexpr0.68\linewidth-2\tabcolsep\relax}@{}}
\toprule
Setting & Value \\
\midrule
Circuit depths & $p=10,20$ \\
System sizes & $n=12,14,16,18$ \\
Hamiltonians per size and depth & 320, 330, 220 and 220, respectively \\
Hamiltonian families & 11 combinations of graph topology and coefficient law \\
Sobol vectors & 3 per Hamiltonian \\
TQA/optimization vectors &  1 TQA, 1 checkpoint after 3 updates of each of Adam and exact QNG  \\
Trajectory initialization & TQA \\
Adam trajectory settings & learning rate $\eta = 0.03$ at $p=10$ and $\eta = 0.01$ at $p=20$ \\
Exact QNG trajectory settings & $\alpha=0.1$ with radius $r = 0.05$ at $p=10$ and $r = 0.03$ at $p=20$ \\
Comparison matrices & Block-diagonal and diagonal approximations of the exact QFIM, training mean, identity and random PSD \\
Architecture ablations & Without Transformer, RWSE, or Hamiltonian graph information \\
Preconditioned vector & 4 unit-normalized Gaussian probes and 1 energy gradient \\
Evaluation regularization & $\alpha=0.05$ \\
\bottomrule
\end{tabular}

\vspace{8mm}

\caption{Optimization with fixed hyperparameters.}
\label{tab:fixed_hyper_setup}
\small
\begin{tabular}{@{}p{0.40\linewidth}p{\dimexpr0.60\linewidth-2\tabcolsep\relax}@{}}
\toprule
Setting & Value \\
\midrule
\multicolumn{2}{@{}c@{}}{\textbf{Shared settings}} \\
\addlinespace[3pt]
Circuit depths & \(p=10,20\) \\
Comparison methods & Full, block-diagonal and diagonal exact QNG, training mean, identity and random PSD \\
Regularization & \(\alpha=0.05\) \\
Euclidean step radius & \(r=0.03\) \\
Momentum & \(\mu=0\) \\
\midrule
\multicolumn{2}{@{}c@{}}{\textbf{One-step optimization}} \\
\addlinespace[3pt]
Hamiltonian--parameter pairs & Same as in Table~\ref{tab:geometry_setup} \\
Evaluation metric & Normalized one-step gain \(\Delta s\) \\
\midrule
\multicolumn{2}{@{}c@{}}{\textbf{Multi-step optimization}} \\
\addlinespace[3pt]
System sizes & \(n=12,14\) \\
Hamiltonian families & Law A on complete, ER and 3-regular graphs; law D on ER and 3-regular graphs \\
Instances per family and size & 4 \\
Hamiltonians per depth & \(40 \) \\
Initialization & TQA \\
Evaluation budget & 2,000 quantum evaluations \\
Evaluation metrics & Normalized AUC and returned solution quality \\
\bottomrule
\end{tabular}
\end{table}

\begin{table}[htbp]
\centering
\caption{Optimization with tuned hyperparameters.}
\label{tab:tuned_optimization_setup}
\small
\begin{tabular}{@{}p{0.30\linewidth}p{\dimexpr0.70\linewidth-2\tabcolsep\relax}@{}}
\toprule
Setting & Value \\
\midrule

Hamiltonian families & Complete-graph spin glass; unweighted 3-regular Max-Cut \\
System sizes & $n=16,18$ \\
Circuit depths & $p=10,20$ \\
Total problem settings & \(8\) \\
Tuning Hamiltonians & 20 per setting \\
Evaluation Hamiltonians & 40 per setting \\
Instance reuse &  Across depths \\
Initialization & TQA \\
Evaluation budget & 2,000 quantum evaluations \\
Selection criterion from tuning & Highest mean normalized AUC on the tuning instances \\

Paired uncertainty estimates & 95\% percentile-bootstrap confidence intervals using 10,000 resamples \\
\midrule
\multicolumn{2}{@{}c@{}}{\textbf{Finite-shot evaluation}} \\
\addlinespace[3pt]
Optimizer selection & 3 highest-ranked methods by overall noiseless mean AUC \\
Shots per energy evaluation & 2,048 and 8,192 \\
Gradient estimation & Central finite differences with increment \(0.05\) \\
Hyperparameters & Fixed at the values selected in noiseless evaluation \\
\bottomrule
\end{tabular}

\vspace{8mm}

\caption{Hyperparameter search spaces. For each of the 8 problem settings, each tuned optimizer receives 32 TPE trials, including 12 initial random trials. Each configuration is evaluated on 20 tuning Hamiltonians  under the 2,000 evaluation budget. For each problem setting, we select the configuration with the highest mean normalized AUC on the tuning Hamiltonians.}
\label{tab:hpo_ranges}
\begin{tabular}{@{}llll@{}}
\toprule
Optimizer & Hyperparameter & Range & Scale \\
\midrule
Neural QNG and exact QNG variants & Regularization \(\alpha\) & \([10^{-3},1]\) & Log \\
 & Step radius $r$ & $[10^{-3},0.3]$ & Log \\
 & Momentum $\mu$ & $[0,0.95]$ & Linear \\
\midrule
Identity with momentum & Step radius $r$ & $[10^{-3},0.3]$ & Log \\
 & Momentum $\mu$ & $[0,0.95]$ & Linear \\
\midrule
Adam & Learning rate & $[10^{-4},0.3]$ & Log \\
\midrule
SGD with momentum & Learning rate & $[10^{-4},0.5]$ & Log \\
 & Momentum & $[0,0.95]$ & Linear \\
\midrule
RMSprop & Learning rate & $[10^{-4},0.3]$ & Log \\
 & Squared-gradient decay & $[0.8,0.999]$ & Linear \\
\midrule
SPSA & Initial step size $a_0$ & $[10^{-3},0.5]$ & Log \\
 & Initial perturbation $c_0$ & $[10^{-3},0.3]$ & Log \\
\midrule
QN-SPSA & Learning rate & $[10^{-4},0.5]$ & Log \\
 & Perturbation scale & $[10^{-3},0.3]$ & Log \\
 & Metric regularization & $[10^{-4},1]$ & Log \\
\midrule
COBYLA & Initial trust-region radius & $[10^{-3},1]$ & Log \\
\midrule
L-BFGS-B & Fixed configuration & --- & --- \\
\bottomrule
\end{tabular}
\end{table}

\begin{table}[htbp]
\centering
\caption{Logical quantum evaluation costs and iteration counts under a budget of 2,000 evaluation units, with \(m=2p\) parameters. Each energy evaluation, fidelity evaluation, and independently acquired QFIM entry is charged 1 unit. One unit is reserved for initial energy evaluation. A full energy gradient is charged \(2m\) units. QN-SPSA iteration counts include rejected proposals.}
\label{tab:quantum_cost}
\small
\setlength{\tabcolsep}{5.5pt}
\begin{tabular}{@{}lcccrr@{}}
\toprule
Method & \shortstack{Cost for \\ gradient} & \shortstack{Cost for \\ metric} & \shortstack{Total cost \\per iteration} & \shortstack{Total iterations \\ $p=10$} & \shortstack{Total iterations \\ $p=20$} \\
\midrule
Neural QNG & $2m$ & $0$ & $2m+1$ & 48 & 24 \\
Training mean & $2m$ & $0$ & $2m+1$ & 48 & 24 \\
Identity & $2m$ & $0$ & $2m+1$ & 48 & 24 \\
Random PSD & $2m$ & $0$ & $2m+1$ & 48 & 24 \\
Adam, SGD, RMSprop & $2m$ & $0$ & $2m+1$ & 48 & 24 \\
Exact QNG & $2m$ & $\frac{m(m+1)}{2}$ & $2m+1+\frac{m(m+1)}{2}$ & 7 & 2 \\
Exact block-diagonal QNG & $2m$ & $3p$ & $2m+1+3p$ & 28 & 14 \\
Exact diagonal QNG & $2m$ & $m$ & $3m+1$ & 32 & 16 \\
SPSA & $2$ & $0$ & $3$ & 666 & 666 \\
QN-SPSA & $2$ & $4$ & $7$ & 285 & 285 \\
\midrule
COBYLA & $0$ & $0$ & $1$ per request & Variable & Variable \\
L-BFGS-B & $2m$ & $0$ & $2m+1$ per request & Variable & Variable \\
\bottomrule
\end{tabular}

\par\vspace{8mm}
\normalsize

\caption{Evaluation setup at the unseen circuit depth \(p=15\). Both experiments sample Hamiltonians from the 5 families specified for multi-step optimization in Table~\ref{tab:fixed_hyper_setup}.}
\label{tab:p15_setup}
\small
\begin{tabular}{@{}p{0.24\linewidth}p{0.38\linewidth}p{\dimexpr0.38\linewidth-4\tabcolsep\relax}@{}}
\toprule
Setting & Geometry evaluation & Multi-step optimization \\
\midrule
System sizes & $n=6,8,10,12,14$ & $n=12,14$ \\
Hamiltonians per size & 156, 160, 174, 200 and 200, respectively  & 20 at each size (4 per family)\\
Parameter vectors & 3 Sobol vectors, 1 TQA vector, 1 checkpoint each from Adam and exact QNG & 1 shared TQA initial vector\\TQA initialization & Unperturbed & Gaussian $\mathcal{N}(0,0.01^2)$ perturbation \\
Adam checkpoint  & After 3 updates;  $\eta = 0.02$ & --- \\
Exact QNG checkpoint & After 3 updates; $\alpha=0.1$, $r = 0.04$ & --- \\
Comparison methods & Exact block-diagonal/diagonal QFIM, identity and random PSD & Exact full/block-diagonal/diagonal QNG, identity and random PSD \\
Regularization & $\alpha=0.05$  & $\alpha=0.05$  \\
Update settings & --- & $r=0.03$, $\mu=0$ \\
Evaluation budget & --- & 2,000  \\
\bottomrule
\end{tabular}
\par\medskip
\begin{minipage}{\linewidth}
\footnotesize
At the familiar system sizes \(n=6,8,10\), 490 Hamiltonian instances remain after excluding instances equivalent to training Hamiltonians under qubit relabeling. No unweighted 3-regular Max-Cut instances remain at \(n=6,8\). At \(n=10\), there are 13 instances equivalent to 2 validation Hamiltonians. The ER sampling at \(p=15\) permits disconnected graphs, including 44 instances at familiar sizes and 4 at unseen sizes.
\end{minipage}
\end{table}

\clearpage
\section{Comparison of exact and predicted QFIM}
\label{qfim_compare}
\begin{figure}[H]
\centering
\includegraphics[
  width=\linewidth,
  height=0.80\textheight,
  keepaspectratio
]{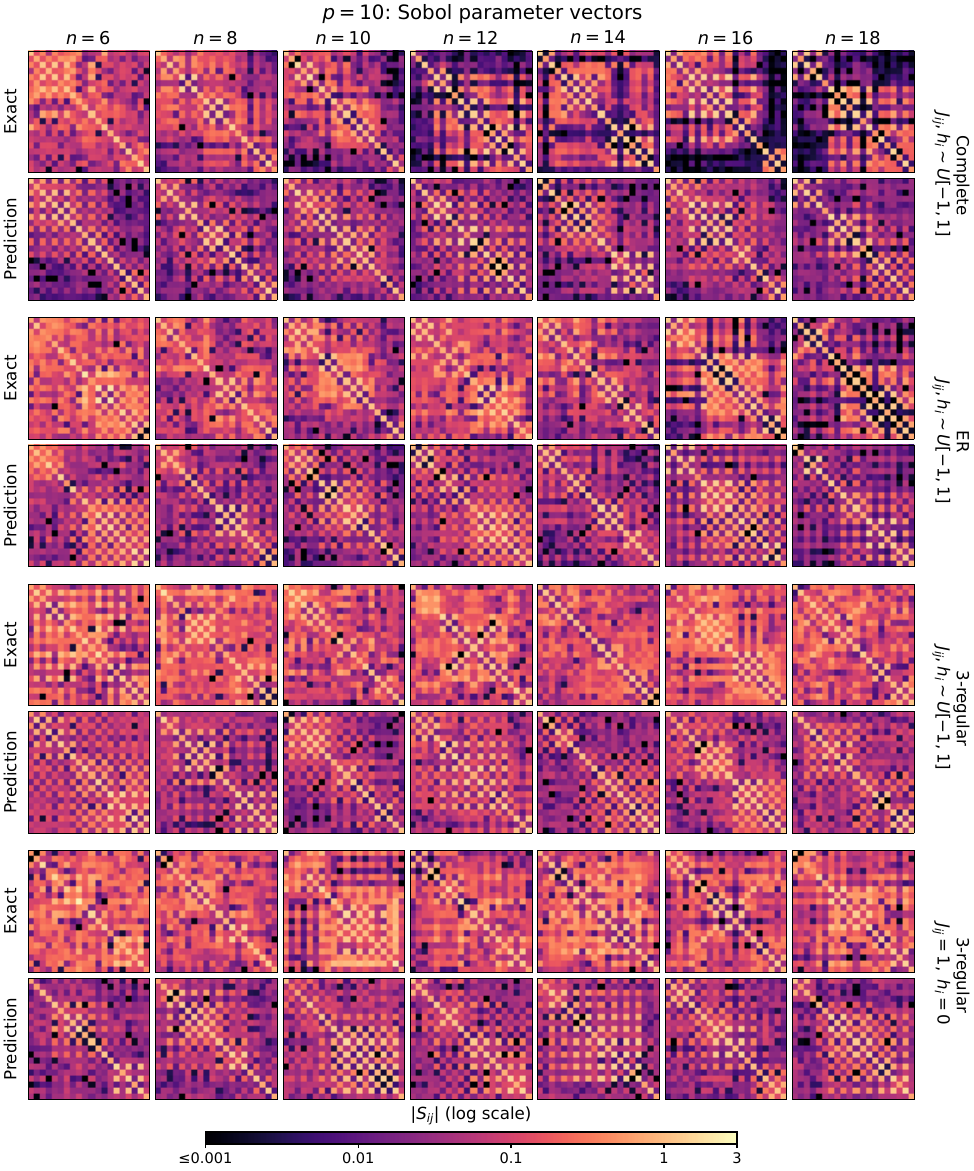}
\caption{Exact and predicted normalized QFIMs at $p=10$ for Sobol parameter vectors.}
\label{fig:qfim_p10_sobol}
\end{figure}

\begin{figure}[htbp]
\centering
\includegraphics[
  width=\linewidth,
  height=0.80\textheight,
  keepaspectratio
]{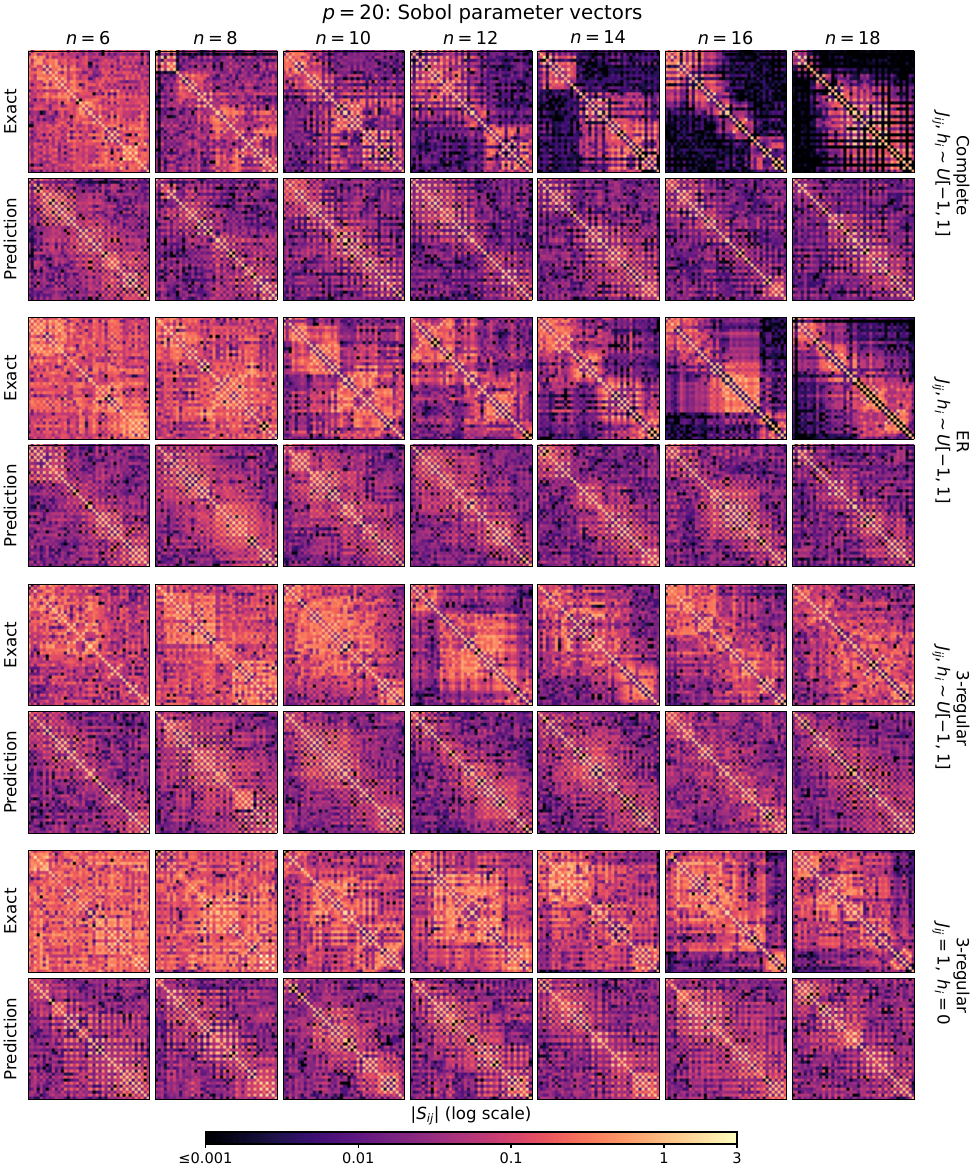}
\caption{Exact and predicted normalized QFIMs at $p=20$ for Sobol parameter vectors.}
\label{fig:qfim_p20_sobol}
\end{figure}

\begin{figure}[htbp]
\centering
\includegraphics[
  width=\linewidth,
  height=0.80\textheight,
  keepaspectratio
]{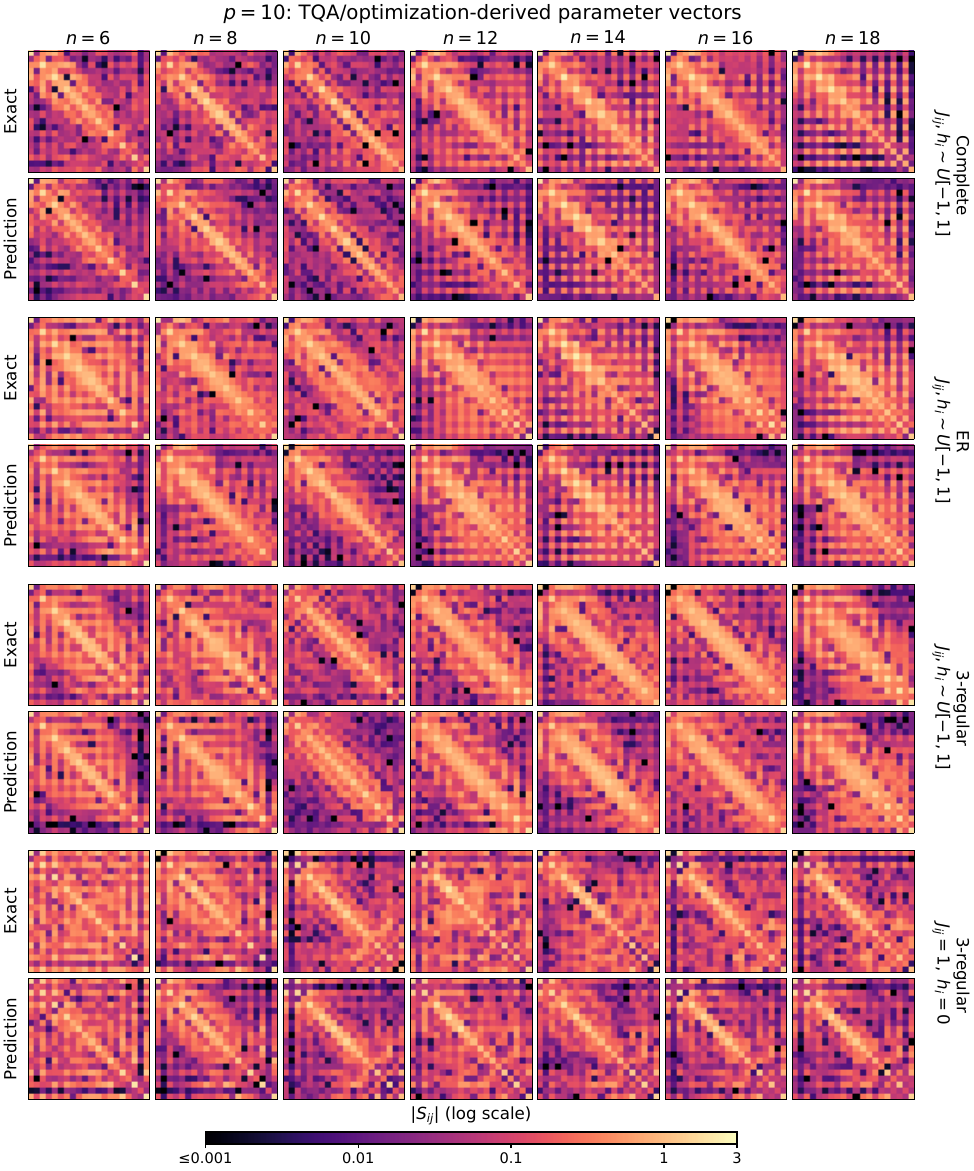}
\caption{Exact and predicted normalized QFIMs at $p=10$ for TQA initializations and optimization-derived parameter vectors.}
\label{fig:qfim_p10_tqa}
\end{figure}

\begin{figure}[htbp]
\centering
\includegraphics[
  width=\linewidth,
  height=0.80\textheight,
  keepaspectratio
]{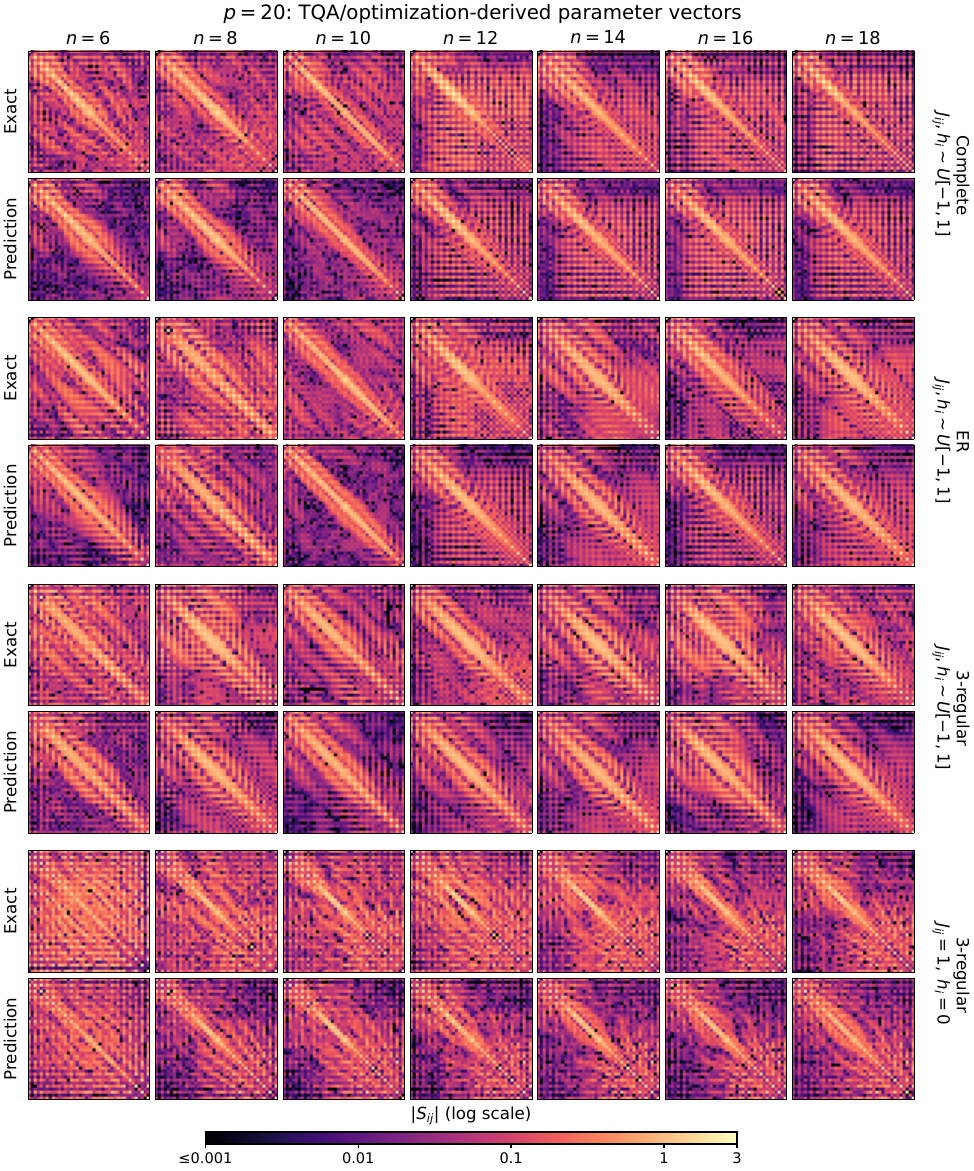}
\caption{Exact and predicted normalized QFIMs at $p=20$ for TQA initializations and optimization-derived parameter vectors.}
\label{fig:qfim_p20_tqa}
\end{figure}

Figures~\ref{fig:qfim_p10_sobol}--\ref{fig:qfim_p20_tqa} compare exact and predicted normalized QFIMs for 4 Hamiltonian families across different system sizes. For each Hamiltonian family, system size, depth and parameter category, we select the example closest to the mean matrix cosine similarity. Only the unweighted 3-regular Max-Cut examples at \(n=6,8\) use training Hamiltonians.

\section{Optimization trajectories and paired comparisons}
\subsection{Noiseless evaluation}
\label{noiseless_evaluation}
\begin{figure}[htbp]
\centering
\includegraphics[width=0.95\linewidth]{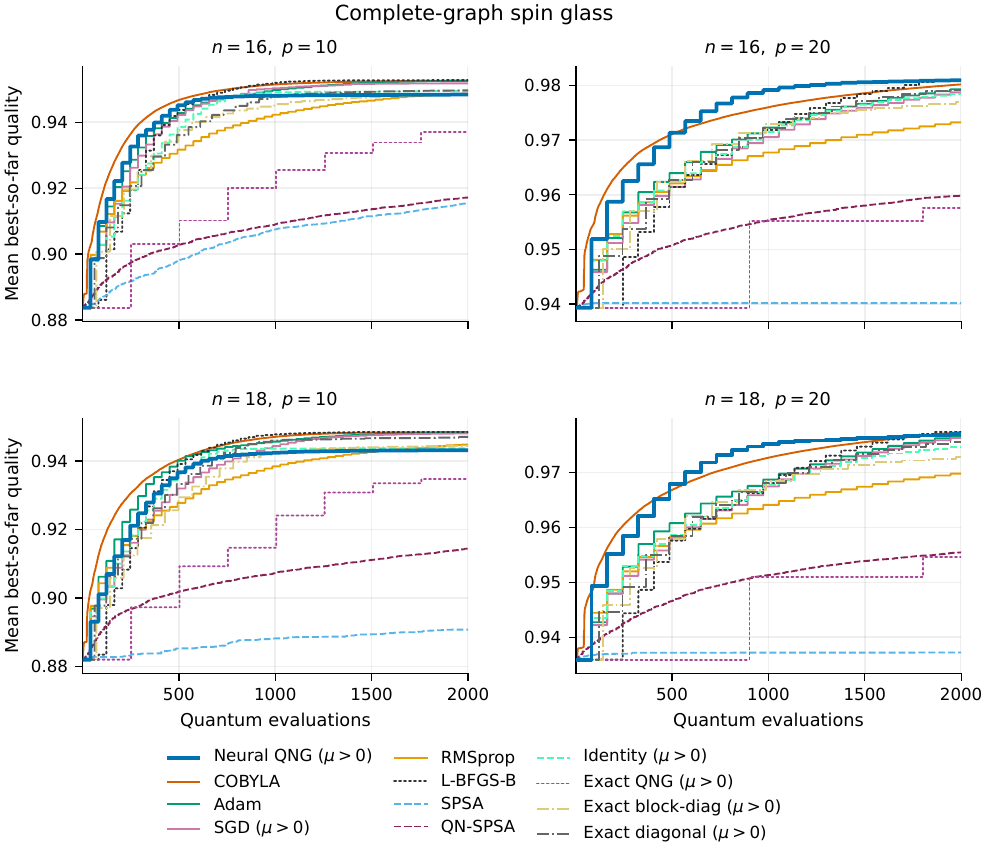}
\caption{Mean best-so-far solution quality for complete-graph spin-glass Hamiltonians under a budget of 2,000 quantum evaluations. Curves average 40 Hamiltonians, after averaging model seeds within each Hamiltonian.}
\label{fig:best_so_far_spin_glass}
\end{figure}

\begin{figure}[htbp]
\centering
\includegraphics[width=0.95\linewidth]{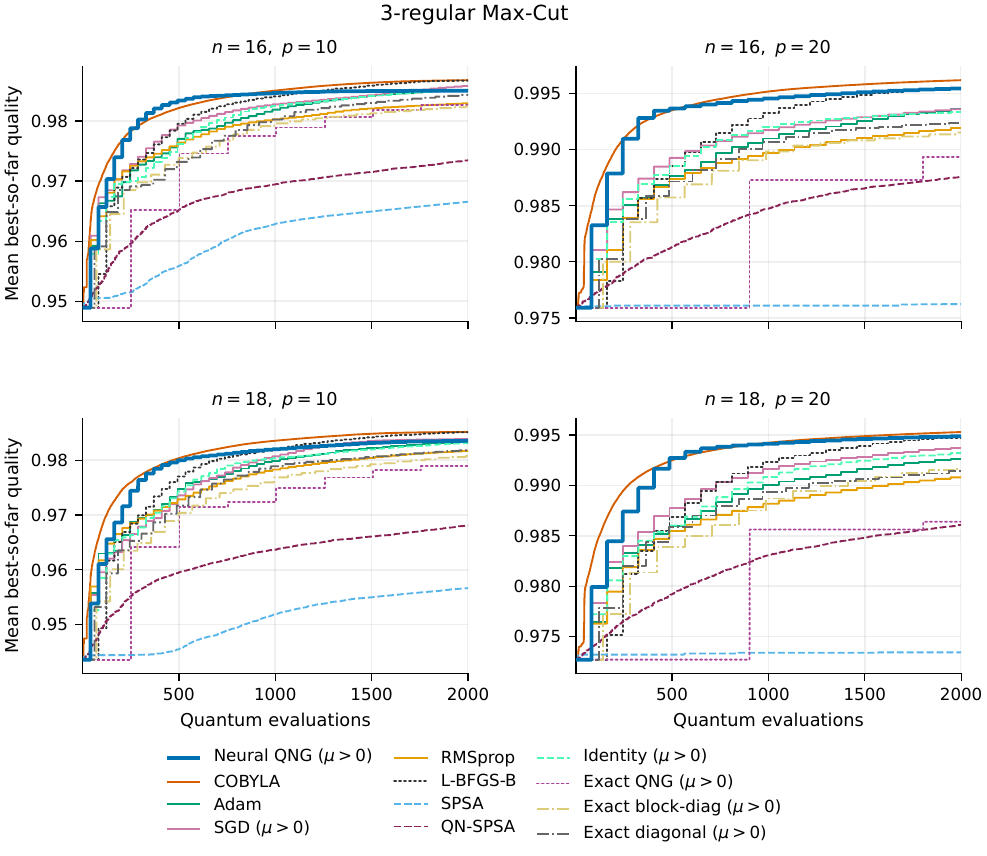}
\caption{Mean best-so-far solution quality for unweighted 3-regular Max-Cut under a budget of 2,000 quantum evaluations. Curves average 40 Hamiltonians, after averaging model seeds within each Hamiltonian.}
\label{fig:best_so_far_maxcut}
\end{figure}

\subsection{Paired AUC comparisons across all problem settings}
\label{app:additional_results}
\begin{figure}[H]
\centering
\includegraphics[width=0.95\linewidth]{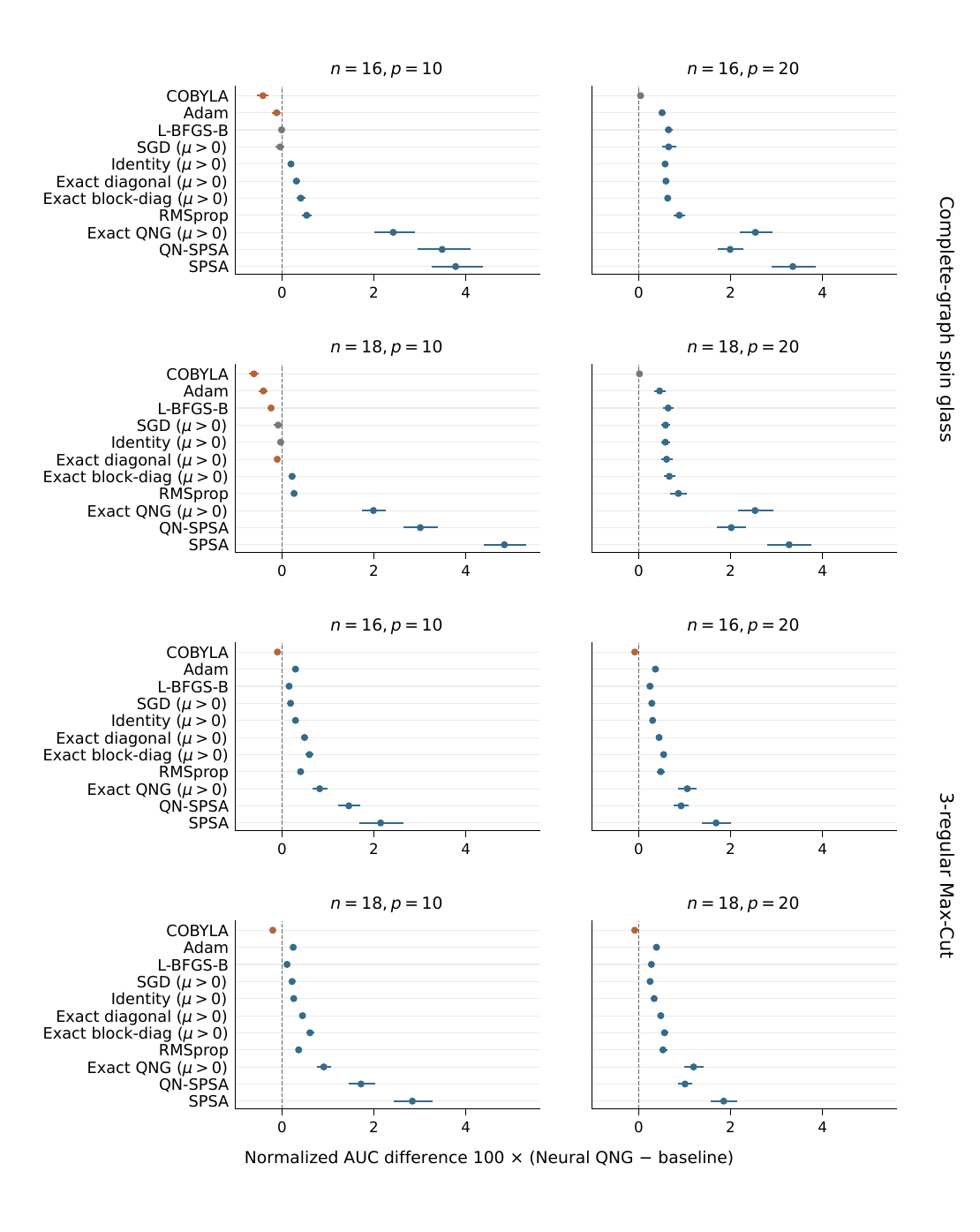}
\caption{Normalized AUC comparisons across all 8 problem settings. Dots show $100$ times the mean difference between Neural QNG and each baseline on 40 Hamiltonians. Bars are paired 95\% percentile-bootstrap intervals from 10,000 resamples. Blue, orange and gray indicate intervals above, below and including 0. Positive values favor Neural QNG.}
\label{fig:tuned_paired_auc}
\end{figure}

\subsection{Effects of matrix structure and momentum}
\label{additional-compare}
\begin{figure}[htpb]
\centering
\includegraphics[width=0.98\linewidth]{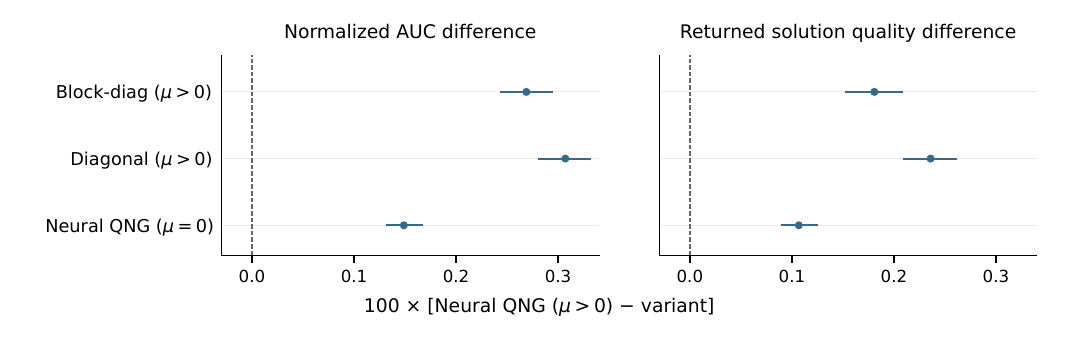}
\caption{Effects of matrix structure and momentum on normalized AUC and returned solution quality. Dots show $100$ times the mean difference between full Neural QNG with momentum and each variant. For each of the 40 evaluation seeds, we average paired differences equally across the 8 settings. Bars show paired 95\% percentile-bootstrap confidence intervals obtained from 10,000 resamples of these 40 averages. Variants inherit the full method's selected hyperparameters, except for the specified modification. Positive values favor the proposed method.}
\label{fig:structure_momentum}
\end{figure}

\clearpage
\subsection{Finite-shot evaluation}
\label{shot-based-sim}
\begin{figure}[H]
\centering
\includegraphics[width=\linewidth,height=0.80\textheight,keepaspectratio]{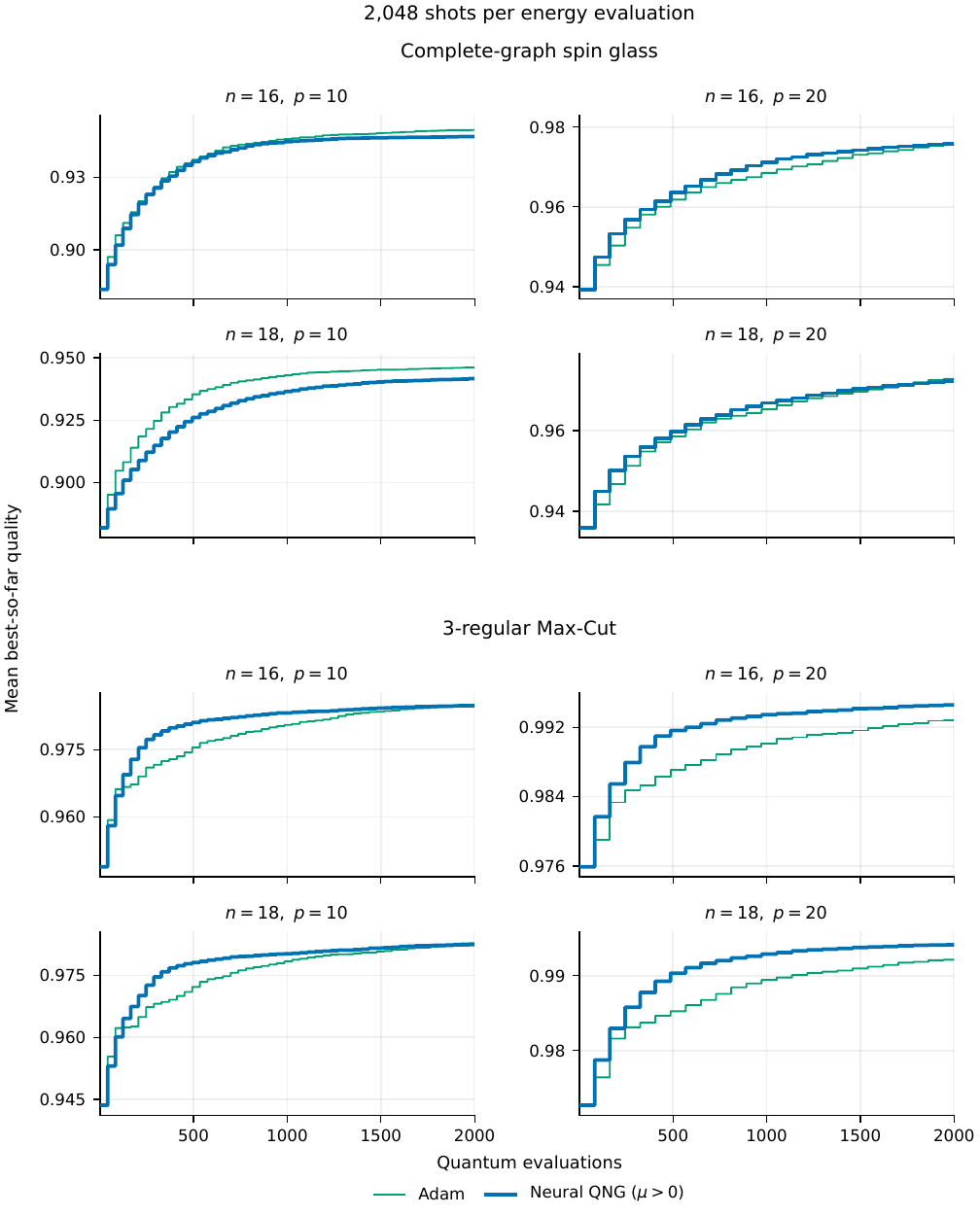}
\caption{Finite-shot optimization with 2048 shots per energy evaluation. The upper 4 subplots show complete-graph spin-glass Hamiltonians and the lower 4 show 3-regular Max-Cut Hamiltonians.}
\label{fig:shots_2048}
\end{figure}

\begin{figure}[H]
\centering
\includegraphics[width=\linewidth,height=0.80\textheight,keepaspectratio]{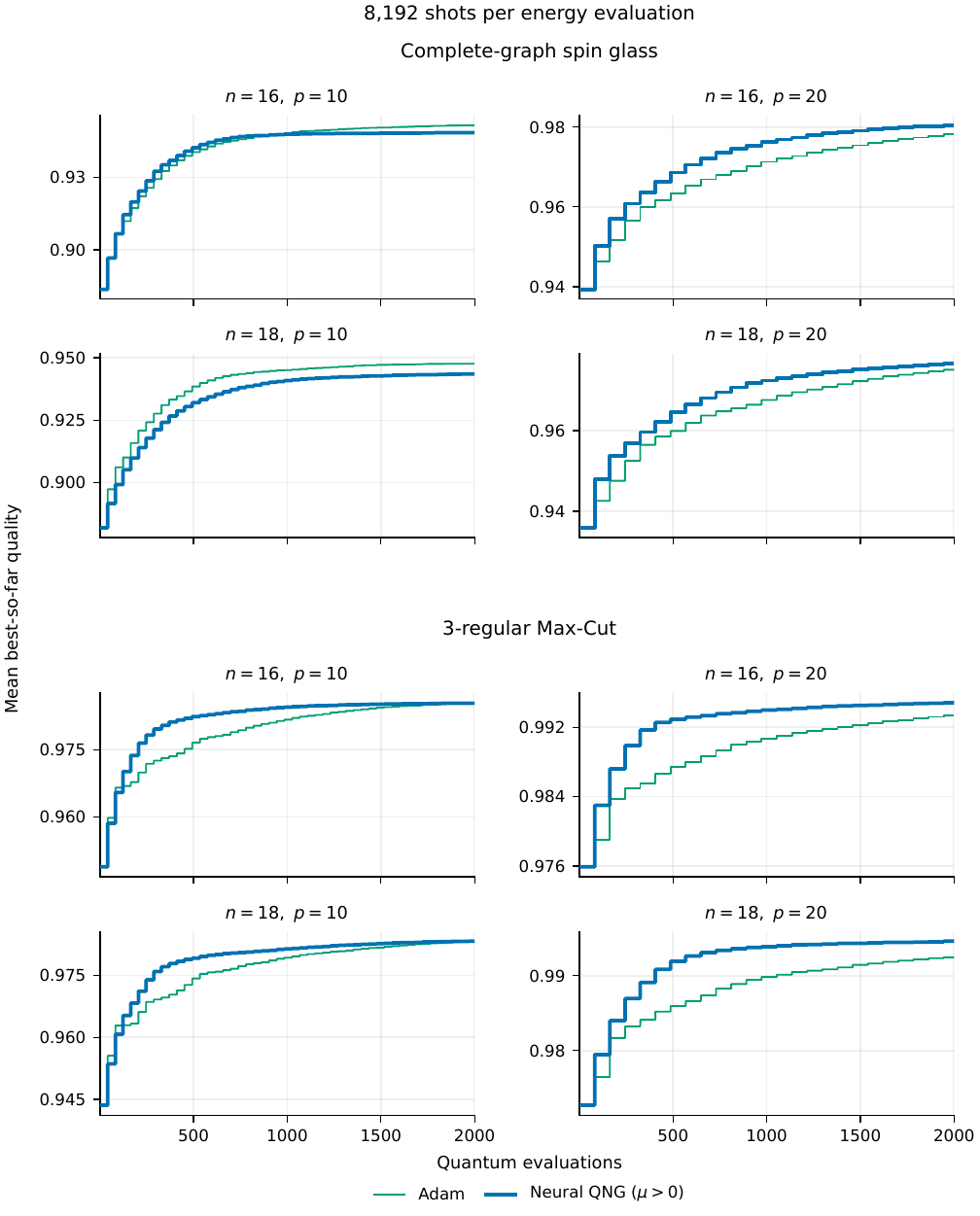}
\caption{Finite-shot optimization with 8192 shots per energy evaluation. The subplot arrangement follows Fig.~\ref{fig:shots_2048}.}
\label{fig:shots_8192}
\end{figure}

Figures~\ref{fig:shots_2048} and~\ref{fig:shots_8192} show mean best-so-far solution quality for Neural QNG and Adam. Curves average 40 Hamiltonians per setting, after averaging model repetitions within each Hamiltonian.

\clearpage
\bibliography{geo_qaoa}

@article{braunstein_caves_1994,
  author = {Samuel L. Braunstein and Carlton M. Caves},
  title = {Statistical distance and the geometry of quantum states},
  journal = {Physical Review Letters},
  volume = {72},
  pages = {3439--3443},
  year = {1994},
  doi = {10.1103/PhysRevLett.72.3439},
}

@inproceedings{hu_2020_gine,
  author = {Weihua Hu and Bowen Liu and Joseph Gomes and Marinka Zitnik and Percy Liang and Vijay Pande and Jure Leskovec},
  title = {Strategies for Pre-training Graph Neural Networks},
  booktitle = {International Conference on Learning Representations},
  year = {2020},
  url = {https://arxiv.org/abs/1905.12265},
}

@inproceedings{dwivedi_2022_rwse,
  author = {Vijay Prakash Dwivedi and Anh Tuan Luu and Thomas Laurent and Yoshua Bengio and Xavier Bresson},
  title = {Graph Neural Networks with Learnable Structural and Positional Representations},
  booktitle = {International Conference on Learning Representations},
  year = {2022},
  eprint = {2110.07875},
  archivePrefix = {arXiv},
  url = {https://arxiv.org/abs/2110.07875},
}

@inproceedings{vaswani_2017_attention,
  author = {Ashish Vaswani and Noam Shazeer and Niki Parmar and Jakob Uszkoreit and Llion Jones and Aidan N. Gomez and Lukasz Kaiser and Illia Polosukhin},
  title = {Attention Is All You Need},
  booktitle = {Advances in Neural Information Processing Systems},
  year = {2017},
  url = {https://arxiv.org/abs/1706.03762},
}

@article{arxiv_1909_02108,
  author = {James Stokes and Josh Izaac and Nathan Killoran and Giuseppe Carleo},
  title = {Quantum Natural Gradient},
  year = {2020},
  eprint = {1909.02108},
  archivePrefix = {arXiv},
  primaryClass = {quant-ph},
  url = {https://arxiv.org/abs/1909.02108},
  doi = {10.22331/q-2020-05-25-269},
  journal = {Quantum},
  volume = {4},
  pages = {269}
}

@misc{arxiv_1411_4028,
  author = {Edward Farhi and Jeffrey Goldstone and Sam Gutmann},
  title = {A Quantum Approximate Optimization Algorithm},
  year = {2014},
  eprint = {1411.4028},
  archivePrefix = {arXiv},
  primaryClass = {quant-ph},
  url = {https://arxiv.org/abs/1411.4028},
}

@article{arxiv_2005_05172,
  author = {Barnaby van Straaten and Bálint Koczor},
  title = {Measurement cost of metric-aware variational quantum algorithms},
  year = {2021},
  eprint = {2005.05172},
  archivePrefix = {arXiv},
  primaryClass = {quant-ph},
  url = {https://arxiv.org/abs/2005.05172},
  doi = {10.1103/PRXQuantum.2.030324},
  journal = {{PRX} Quantum},
  volume = {2},
  pages = {030324}
}

@article{arxiv_2101_05742,
  author = {Stefan H. Sack and Maksym Serbyn},
  title = {Quantum annealing initialization of the quantum approximate optimization algorithm},
  year = {2021},
  eprint = {2101.05742},
  archivePrefix = {arXiv},
  primaryClass = {quant-ph},
  url = {https://arxiv.org/abs/2101.05742},
  doi = {10.22331/q-2021-07-01-491},
  journal = {Quantum},
  volume = {5},
  pages = {491}
}

@article{lucas_2014_ising,
  author = {Andrew Lucas},
  title = {Ising formulations of many {NP} problems},
  journal = {Frontiers in Physics},
  volume = {2},
  pages = {5},
  year = {2014},
  doi = {10.3389/fphy.2014.00005},
  url = {https://arxiv.org/abs/1302.5843}
}

@article{joe_kuo_2008,
  author = {Stephen Joe and Frances Y. Kuo},
  title = {Constructing {Sobol'} Sequences with Better Two-Dimensional Projections},
  journal = {SIAM Journal on Scientific Computing},
  volume = {30},
  number = {5},
  pages = {2635--2654},
  year = {2008},
  doi = {10.1137/070709359},
}

@inproceedings{kingma_ba_2015_adam,
  author = {Diederik P. Kingma and Jimmy Ba},
  title = {{Adam}: A Method for Stochastic Optimization},
  booktitle = {International Conference on Learning Representations},
  year = {2015},
  url = {https://arxiv.org/abs/1412.6980},
}

@inproceedings{loshchilov_2019_adamw,
  author = {Ilya Loshchilov and Frank Hutter},
  title = {Decoupled Weight Decay Regularization},
  booktitle = {International Conference on Learning Representations},
  year = {2019},
  url = {https://arxiv.org/abs/1711.05101},
}

@incollection{powell_1994_cobyla,
  author = {M. J. D. Powell},
  title = {A Direct Search Optimization Method That Models the Objective and Constraint Functions by Linear Interpolation},
  booktitle = {Advances in Optimization and Numerical Analysis},
  pages = {51--67},
  publisher = {Springer},
  year = {1994},
  doi = {10.1007/978-94-015-8330-5_4},
}

@article{byrd_1995_lbfgsb,
  author = {Richard H. Byrd and Peihuang Lu and Jorge Nocedal and Ciyou Zhu},
  title = {A Limited Memory Algorithm for Bound Constrained Optimization},
  journal = {SIAM Journal on Scientific Computing},
  volume = {16},
  number = {5},
  pages = {1190--1208},
  year = {1995},
  doi = {10.1137/0916069},
}

@inproceedings{akiba_2019_optuna,
  author = {Takuya Akiba and Shotaro Sano and Toshihiko Yanase and Takeru Ohta and Masanori Koyama},
  title = {Optuna: A Next-generation Hyperparameter Optimization Framework},
  booktitle = {Proceedings of the 25th ACM SIGKDD International Conference on Knowledge Discovery and Data Mining},
  year = {2019},
  url = {https://arxiv.org/abs/1907.10902},
}

@article{arxiv_2103_09232,
  author = {Julien Gacon and Christa Zoufal and Giuseppe Carleo and Stefan Woerner},
  title = {Simultaneous Perturbation Stochastic Approximation of the Quantum Fisher Information},
  year = {2021},
  eprint = {2103.09232},
  archivePrefix = {arXiv},
  primaryClass = {quant-ph},
  url = {https://arxiv.org/abs/2103.09232},
  doi = {10.22331/q-2021-10-20-567},
  journal = {Quantum},
  volume = {5},
  pages = {567}
}

@misc{arxiv_2610_23296,
  author = {Johannes Jakubik and Isabelle Wittmann and Zaheed Gaffoor and Gciniwe Simphiwe Baloyi and Craig Mahlasi and Etienne Vos and Thomas Brunschwiler and Daniel J. Egger},
  title = {Learning angles for quantum approximate optimization},
  year = {2026},
  eprint = {2610.23296},
  archivePrefix = {arXiv},
  primaryClass = {quant-ph},
  url = {https://arxiv.org/abs/2610.23296},
}

@misc{arxiv_2609_19392,
  author = {Kuan-Cheng Chen and Xiaotian Xu and Hiromichi Matsuyama and Wei-Hao Huang and Haomu Yuan and Yu Yamashiro},
  title = {Transformers as Intrinsic Optimizers for {Quantum Approximate Optimization Algorithm}},
  year = {2026},
  eprint = {2609.19392},
  archivePrefix = {arXiv},
  primaryClass = {quant-ph},
  url = {https://arxiv.org/abs/2609.19392},
}

@misc{arxiv_2407_14761,
  author = {Yu-Chao Huang and Hsi-Sheng Goan},
  title = {{L2O}-$g^{\dagger}$: Learning to Optimize Parameterized Quantum Circuits with {Fubini--Study} Metric Tensor},
  year = {2024},
  eprint = {2407.14761},
  archivePrefix = {arXiv},
  primaryClass = {quant-ph},
  url = {https://arxiv.org/abs/2407.14761},
}

@misc{ba_2016_layernorm,
  author = {Jimmy Lei Ba and Jamie Ryan Kiros and Geoffrey E. Hinton},
  title = {Layer Normalization},
  year = {2016},
  eprint = {1607.06450},
  archivePrefix = {arXiv},
  url = {https://arxiv.org/abs/1607.06450}
}

@article{spall_1992_spsa,
  author = {James C. Spall},
  title = {Multivariate stochastic approximation using a simultaneous perturbation gradient approximation},
  journal = {IEEE Transactions on Automatic Control},
  volume = {37},
  number = {3},
  pages = {332--341},
  year = {1992},
  doi = {10.1109/9.119632},
}

@inproceedings{bergstra_2011_tpe,
  author = {James S. Bergstra and R{\'e}mi Bardenet and Yoshua Bengio and Bal{\'a}zs K{\'e}gl},
  title = {Algorithms for Hyper-Parameter Optimization},
  booktitle = {Advances in Neural Information Processing Systems},
  volume = {24},
  pages = {2546--2554},
  year = {2011},
}

@book{efron_tibshirani_1993_bootstrap,
  author = {Bradley Efron and Robert J. Tibshirani},
  title = {An Introduction to the Bootstrap},
  publisher = {Chapman \& Hall},
  year = {1993},
  doi = {10.1201/9780429246593},
}

@inproceedings{naved_2026_locality,
  author = {Md Mobasshir Arshed Naved and Wenbo Xie and Wojciech Szpankowski and Ananth Grama},
  title = {A Locality-Aware Surrogate for Natural-Gradient Descent in Quantum Optimization},
  booktitle = {Advances in Neural Information Processing Systems},
  year = {2026},
  url = {https://neurips.cc/virtual/2026/poster/155416}
}

\end{document}